\documentclass[11pt,reqno]{amsart}

\usepackage{amsmath,amsthm,amssymb,amsfonts}
\usepackage{bm}
\usepackage{natbib}
\usepackage{bbm}
\usepackage{graphicx}
\usepackage{multirow}
\usepackage{here}
\usepackage{booktabs}
\usepackage{fullpage}
\usepackage{url}
\usepackage{color}
\usepackage[dvipsnames]{xcolor}
\usepackage{mathrsfs}
\usepackage{enumitem}
\usepackage{comment}
\usepackage{subcaption}
\usepackage{hyperref}
\hypersetup{
    colorlinks=true,
    linkcolor=blue,
    citecolor=blue,
    filecolor=magenta,      
    urlcolor=green,
}

\makeatletter

\@addtoreset{equation}{section}
\makeatletter

\newtheorem{theorem}{Theorem}[section]
\newtheorem{corollary}{Corollary}[section]

\newtheorem{proposition}{Proposition}[section]
\newtheorem{assumption}{Assumption}[section]
\theoremstyle{definition}

\newtheorem{remark}{Remark}[section]
\newtheorem{example}{Example}[section]

\DeclareMathOperator{\Var}{Var}

\DeclareMathOperator{\E}{E}
\DeclareMathOperator{\Prob}{P}

\newcommand{\argmin}{\mathop{\rm arg~min}\limits}
\def\diag{{\rm diag}}

\renewcommand{\tilde}{\widetilde}
\renewcommand{\hat}{\widehat}

\allowdisplaybreaks

\makeatother

\begin{document}

\title[]{COIN: Criterion-based Object Inference}
\thanks{The research of D. Kurisu  was partially supported by JSPS KAKENHI Grant Number 26K00323 and that of  H.-G. M\"uller  by NSF grant DMS-2310450.}

\author[D. Kurisu]{Daisuke Kurisu$^*$}
\author[Y. Zhou]{Yidong Zhou$^*$}
\author[T. Otsu]{Taisuke Otsu}
\author[H.-G. M\"uller]{Hans-Georg M\"uller}
\renewcommand{\thefootnote}{\fnsymbol{footnote}}
\footnotetext[1]{The first two authors contributed equally to this work and are listed alphabetically.}

\address[D. Kurisu]{Faculty of Economics, The University of Tokyo\\
7-3-1, Hongo, Bunkyo-ku, Tokyo 113-0033, Japan.
}
\email{d.kurisu@e.u-tokyo.ac.jp}

\address[Y. Zhou]{School of Statistics, University of Minnesota, \\224 Church St S.E.,
Minneapolis, Minnesota 55455, USA.
}
\email{ydzhou@umn.edu}

\address[T. Otsu]{Department of Economics, London School of Economics, Houghton Street,
London, WC2A 2AE, UK.
}
\email{t.otsu@lse.ac.uk}

\address[H.-G. M\"uller]{Department of Statistics, University of California, Davis, \\One Shields
Avenue, Davis, CA, 95616, USA.
}
\email{hgmueller@ucdavis.edu}

\begin{abstract}
Probability distributions, networks, and trees arise as observations in many scientific studies and can be analyzed as random objects in metric spaces. Inference for these objects remains challenging because standard central limit theory does not readily apply. Existing inference procedures often address this difficulty by exploiting the geometry of particular object spaces through local linearizations.  We propose \emph{COIN}, Criterion-based Object Inference, a unified approach to construct confidence regions and hypothesis tests for random objects in general metric spaces. COIN bases inference on the criterion used for estimation and does not require a limiting distribution for the object estimator. For Fr\'echet means and medians and for global and local Fr\'echet regression, COIN works directly with distances between objects. Under regularity conditions, we establish asymptotically exact coverage and consistent rejection of fixed alternatives. Our results include two-sample comparisons of population centers and simultaneous confidence regions for global regression. Simulations with network and distributional responses illustrate coverage and the exclusion of alternatives. Applications to bivariate T cell marker distributions and vertebrate gene trees quantify uncertainty in cell composition across age and in branching relationships. %
\end{abstract}

\maketitle

\section{Introduction}\label{Sec:Intro}
Scientific studies increasingly record probability distributions, networks, and phylogenetic trees as observations. A distribution of cellular measurements describes the composition of a biological sample \citep{saey:16}, a network represents connections among brain regions \citep{bull:09}, and a gene tree records relationships among taxa \citep{yang:12}. These observations can be treated as random objects in a metric space, with a metric that expresses scientifically relevant differences between objects \citep{marr:14,mull:24}. The statistical targets are often objects as well: a population mean tree, a representative network, or a distribution describing a population at a specified age. Confidence regions for these targets are needed to distinguish features supported by the data from those that remain uncertain.

The Fr\'echet mean represents a population center by minimizing expected squared distance \citep{frec:48}; replacing squared distance with distance gives the Fr\'echet median. Fr\'echet regression extends this principle to responses paired with Euclidean predictors \citep{mull:19:6}. Global Fr\'echet regression generalizes linear regression through a weighted squared-distance criterion, whereas local Fr\'echet regression estimates the conditional Fr\'echet mean by local smoothing. These constructions define targets and estimators without requiring addition or scalar multiplication in the response space. While their formulation through criterion minimization applies across a wide range of object spaces, the construction of corresponding confidence regions requires additional distributional theory.

Several methods for Fr\'echet means inference exploit the geometry of particular object spaces. \citet{bhat:05} develop confidence regions and tests from central limit theorems for intrinsic and extrinsic sample means on manifolds. \citet{dai:22} establishes inference on the Hilbert sphere, including Fr\'echet means of multivariate densities under the Fisher--Rao metric. \citet{gine:17} develop tests for means of networks represented by graph Laplacians. For phylogenetic trees, \citet{will:19} constructs confidence sets under an interior population mean assumption, corresponding to a fully resolved tree, while \citet{lamm:24} develop tests for the presence of specified splits that accommodate unresolved means. An alternative to a normal approximation for the estimator is the empirical likelihood method of \citet{KuOt:26}, which covers Fr\'echet means, medians and local regression on manifolds, accommodating nonstandard behavior of the sample mean through estimating equations in local manifold coordinates.

For regression with univariate distributional responses, \citet{pete:21} develop Wasserstein tests of predictor effects and confidence bands for the regression target at a fixed predictor value. For covariance matrices under the Bures--Wasserstein metric, \citet{xu:25:2} establish a pointwise central limit theorem leading to confidence regions, as well as tests of global predictor effects; \citet{xu:25:1} extend testing to partial effects. \citet{van:26} develop instrumental-variable regression for distributional outcomes, with inference on coefficient functions and simultaneous bands over quantile levels. These methods exploit representations of the response objects by quantile functions or matrix coordinates. For responses in general metric spaces, \citet{song:26} develop tests of global and partial regression effects. Such tests assess whether predictors contribute to a regression relationship, whereas confidence regions at specified predictor values quantify uncertainty about the corresponding response objects.

Inference in general metric spaces also extends beyond confidence regions for population summaries of objects; such inference includes Fr\'echet analysis of variance %
\citep{mull:19:5}; testing  equality of probability laws and independence in general metric spaces \citep{mull:24,wang:24:1,chen:26}; and conformal methods to construct prediction regions for future observations \citep{ZhMu:25}. Here we construct confidence regions for population centers and regression functions, as well as tests of equality of centers for scenarios where populations may differ in dispersion.

The main difficulty in obtaining a common confidence construction for random objects is that standard estimation theory does not provide tractable limiting distributions. Object spaces may be infinite-dimensional or have singularities, and estimators are usually defined only implicitly as criterion minimizers. Even on a smooth manifold, a sample Fr\'echet mean can converge more slowly than the usual square-root rate and have a nonnormal limit \citep{ElHu19}. Bounds on estimation error may  be available while an exact convergence rate or usable limiting law is not available.  In regression one needs to consider additional errors from estimated weights and, for local regression, smoothing bias. A unified approach that we seek here must account for these errors. %

Inference through criterion values has a long history, including confidence regions constructed from estimated risk \citep{robi:06}. Universal inference uses sample splitting and likelihood comparisons to obtain finite-sample coverage guarantees \citep{wass:20}, and \citet{dey:26} extend this approach to general risk minimizers under a strong central condition on the loss. \citet{taka:26} develop confidence sets for criterion minimizers in metric spaces without requiring the estimator's limiting distribution. They establish coverage and bounds on the diameter of the resulting sets and note that their results extend to Fr\'echet means. Their construction compares candidate and reference criterion values on the same inference sample, with the reference estimated from a separate sample; notably  they do not cover nuisance parameters.  \citet{miya:26} constructs confidence sets for the entire, possibly non-unique, set of Fr\'echet means. The set contains each candidate whose empirical Fr\'echet function exceeds that of every competing object by at most a common multiple of the estimated standard deviation of their difference, with the multiple calibrated by a Gaussian multiplier bootstrap. In work concurrent with this paper, \citet{kuch:26} form confidence sets from estimates computed on separate batches of the data, keeping each candidate for which the batch estimates pass a test of median unbiasedness or a related scale-invariance property. For the case of a unique Fr\'echet mean, their asymptotically exact construction is based on tangent cones and logarithm maps in a geodesic space with curvature bounded below. %

Our proposed approach, Criterion-based Object Inference (COIN), instead estimates the target and nuisance parameters using all $n$ observations, then compares the criterion average at a candidate object on a working subsample of size $m$ with the minimized empirical criterion from the full sample. If the working size tends to infinity sufficiently slowly, estimation errors are negligible relative to the criterion fluctuation. A Gaussian approximation calibrates this scalar contrast using a variance estimate computed from the full sample, and the confidence region retains the candidates not rejected by the test. The working subsample thus separates criterion variation from estimation error. %

Because this comparison involves a single scalar contrast at each candidate, the pointwise theory requires central limit theorems for criterion values at fixed objects and bounds on the convergence rates for the estimated target and nuisance parameters, rather than a uniform central limit theorem for studentized comparisons between all pairs of objects. This construction has the major advantage that it accommodates estimated nuisance parameters and criteria that vary with the sample size, such as the kernel-weighted criterion of local Fr\'echet regression. Estimated nuisance parameters are essential in many applications, not least the construction of simultaneous confidence regions for global Fr\'echet regression, which requires weights that depend on the mean and covariance of the predictors. While existing criterion-based methods provide confidence sets for potentially infinite-dimensional parameters, to our knowledge none yields simultaneous confidence regions for regression functions with responses in general metric spaces. In contrast, COIN provides asymptotically valid simultaneous confidence regions for global Fr\'echet regression over compact sets of predictor values. %

Our main contributions are as follows.
\begin{itemize}
\item %
We establish a general theory for the COIN criterion contrast at unique minimizers of population criteria in metric spaces, allowing estimated finite-dimensional nuisance parameters, which for example are present in Fr\'echet regression.   The theory applies to $M$-estimators with Euclidean or non-Euclidean parameters and only requires bounds on their estimation errors, rather than their exact convergence rates or limiting distributions. Under suitable regularity  conditions on criterion fluctuations and estimation errors, COIN achieves asymptotically exact coverage and consistently rejects fixed alternatives.
\item COIN enables unified inference for a broad range of metric space-valued population objects.   Specifically, we obtain confidence regions for Fr\'echet means and medians, two-sample tests of equality of these centers, regardless of differences in dispersion, as well as  pointwise confidence regions for global and local Fr\'echet regression. %
For local regression, we extend the general theory to criteria that change with the bandwidth and control smoothing bias relative to the criterion fluctuation.
\item We extend COIN to simultaneous inference for global Fr\'echet regression. Over a compact set of predictor values, we construct simultaneous confidence regions using an intermediate Gaussian approximation to the criterion process. The approximation is established using empirical process theory and provides uniform control of errors arising from estimating the regression function, weights and variances. A Gaussian multiplier bootstrap then yields critical values that account for dependence across predictor values.
\item For metric space-valued population targets, COIN provides an intrinsic distance-based approach that requires neither an embedding of the object space nor differentiation with respect to the object. The resulting  confidence regions adapt to the local curvature of the criterion, allowing uncertainty to vary across directions. %
For pointwise inference, critical values are obtained directly from normal quantiles and estimated variances, without repeatedly re-estimating the target object.
\end{itemize}

Simulations with network responses under global regression and univariate distributions as responses under local regression illustrate coverage and increasing power against alternatives as sample size grows. Two applications show how the constructed confidence regions can inform scientific interpretation. For bivariate T cell marker distributions from $205$ donors, we utilize local regression to quantify  variation with age; COIN also proves useful to quantify uncertainty for the relative abundance of marker populations. For $1193$ vertebrate gene trees, we construct a joint region for topology and branch lengths around an unresolved mean tree, which reveals the cartilaginous and ray-finned fish groupings while retaining several possible relationships among lungfish, coelacanth and tetrapods. %

Section~\ref{sec:bench} introduces COIN through inference for a Fr\'echet mean. Section~\ref{sec:gen} develops the general theory. In Section~\ref{sec:app} we demonstrate specific applications to means, medians and regression for data in metric spaces. In Sections~\ref{sec:sim} and \ref{sec:data} we present simulations and data illustrations.  Proofs and additional results for the tree application are  in Appendices~\ref{app:gen}--\ref{app:data-trees}.

\section{Intrinsic inference for Fr\'echet mean}\label{sec:bench}

To motivate our approach, we first consider the classical problem of inference for a Fr\'echet mean. Let $(\mathcal M,d)$ be a metric space and let $W$ be a random object taking values in $\mathcal M$. The population Fr\'echet mean \citep{frec:48} is defined by
\[
\omega_0=\argmin_{\omega\in\mathcal M} Q(\omega),
\]
where $Q(\omega)=\E[d^2(\omega,W)]$ is the population Fr\'echet function. This formulation encompasses a wide range of non-Euclidean objects, including distributions, networks, and compositional data. When $\mathcal M=\mathbb R^r$ with the Euclidean metric, $\omega_0$ reduces to the ordinary population mean. Our objective is to construct an intrinsic confidence region for $\omega_0$.

A key difficulty is that the asymptotic behavior of the sample Fr\'echet mean can be highly nonstandard. In general metric spaces, the estimator may converge at a rate different from the usual rate, and its limiting distribution may be difficult to characterize or may depend delicately on the local geometry of the space. Existing approaches therefore typically rely on local geometric approximations, such as tangent-space representations, coordinate charts, or asymptotic expansions of the Fr\'echet mean itself. While successful in specific settings, such methods require substantial geometric structure and can be difficult to extend beyond particular classes of object spaces.

Our approach avoids characterizing the distribution of the sample Fr\'echet mean. The key observation is that the defining property of $\omega_0$ is its characterization as the minimizer of the criterion function $Q(\omega)$. Thus, for any candidate value $\omega\in\mathcal M$, the population criterion gap $Q(\omega)-Q(\omega_0)$ is equal to zero at $\omega=\omega_0$ and is strictly positive otherwise, provided that the minimizer is unique. This gap separates the true object from fixed alternatives without requiring a linear representation of $\mathcal M$.
To exploit this separation while avoiding the distribution theory of the sample Fr\'echet mean, we introduce an intermediate sample size $m=m_n$ such that $m\to\infty$ and $m/n\to0$. The Fr\'echet mean is estimated using the full sample of size $n$, while the criterion fluctuation used for inference is evaluated on only $m$ observations. This separation of scales is essential: the stochastic fluctuation of the criterion occurs on the $\sqrt m$ scale, whereas the plug-in error from replacing $\omega_0$ by the full-sample Fr\'echet mean is asymptotically negligible under much weaker requirements than would be needed if the full sample were used in the statistic. In this way, the method requires only a convergence-rate bound for the sample Fr\'echet mean, not its limiting distribution.

Specifically, for a candidate value $\omega\in\mathcal M$, consider the oracle statistic
\[
\tilde T_m(\omega)=\frac1{\sqrt m}\sum_{i=1}^m\{d^2(\omega,W_i)-Q(\omega)\}+\sqrt m\{Q(\omega)-Q(\omega_0)\}.
\]
When $\omega=\omega_0$, the criterion gap vanishes and the statistic has a centered Gaussian limit. In contrast, for any fixed $\omega\neq\omega_0$, uniqueness of the Fr\'echet mean implies $Q(\omega)-Q(\omega_0)>0$, and the positive gap is magnified by the factor $\sqrt m$, so that $\tilde T_m(\omega)$ diverges. This null-versus-alternative separation is the fundamental mechanism underlying the proposed procedure. The challenge is to reproduce this behavior without knowledge of the population criterion.

The statistic $\tilde T_m(\omega)$ is infeasible because both $Q(\omega)$ and $Q(\omega_0)$ are unknown. A natural idea is therefore to replace these quantities by their empirical counterparts. Let $Q_n(\omega)=\frac1n\sum_{i=1}^n d^2(\omega,W_i)$ be the empirical Fr\'echet function and $\hat\omega=\mathrm{argmin}_{\omega\in\mathcal M}Q_n(\omega)$ be the sample Fr\'echet mean. Since $Q_n(\hat\omega)$ is the empirical analogue of $Q(\omega_0)$, a feasible version of the oracle statistic is obtained by replacing the unknown population quantities with their sample counterparts. A direct replacement based on the full sample would generally require a detailed understanding of the asymptotic behavior of $\hat\omega$ or $Q_n(\hat\omega)$. This is precisely what we wish to avoid. Instead, we retain the scale separation introduced above. Specifically, the sample Fr\'echet mean is computed using the full sample of size $n$, while the empirical fluctuation is evaluated using only the first $m$ observations, where $m\to\infty$ and $m/n\to0$. The resulting statistic is
\[
T_{m,n}(\omega)=\frac1{\sqrt m}\sum_{i=1}^{m}\{d^2(\omega,W_i)-Q_n(\hat\omega)\}.
\]
The crucial feature of this construction is that the estimation error in $\hat\omega$ enters only through the centering term $Q_n(\hat\omega)$. Because $m$ grows more slowly than $n$, the scaled centering error $\sqrt m\{Q_n(\hat\omega)-Q(\omega_0)\}$ is asymptotically negligible under suitable rate conditions. Consequently, $T_{m,n}(\omega_0)$ has the same first-order behavior as the oracle statistic, without requiring a limiting distribution for the sample Fr\'echet mean itself.

The use of the intermediate sample size $m$ is not merely a technical device. One might instead consider the full-sample statistic $T_{n,n}(\omega)=\frac1{\sqrt n}\sum_{i=1}^n\{d^2(\omega,W_i)-Q_n(\hat\omega)\}$. At $\omega=\omega_0$, however, this statistic depends on the empirical criterion gap $\sqrt n\{Q_n(\omega_0)-Q_n(\hat\omega)\}$, whose behavior generally requires a sharp characterization of the local behavior of the empirical Fr\'echet minimizer and the criterion function. In many object spaces, the relevant convergence rates or local expansions are unknown, nonstandard, or sensitive to the geometry of the underlying space. The proposed statistic $T_{m,n}(\omega)$ avoids this difficulty by separating the estimation and inference scales, thereby reducing the required input to a convergence-rate bound for $\hat\omega$.

Although $T_{m,n}(\omega)$ avoids the need to characterize the distribution of the sample Fr\'echet mean, its null distribution depends on the unknown variance $V(\omega_0)=\Var\{d^2(\omega_0,W)\}$. We will show that $T_{m,n}(\omega_0)\leadsto N(0,V(\omega_0))$. Letting $\hat V_n$ be a consistent estimator of $V(\omega_0)$, an asymptotically valid confidence region for the Fr\'echet mean is then obtained by inverting our statistic:
\[
\mathcal C_{1-\alpha}
=
\left\{
\omega\in\mathcal M:
T_{m,n}(\omega)
\le
z_{1-\alpha}\hat V_n^{1/2}
\right\},
\]
where $z_{1-\alpha}$ is the $(1-\alpha)$-quantile of the standard normal distribution. In Section \ref{sec:boot}, we also present a multiplier bootstrap method as an alternative to the normal approximation.

The preceding discussion suggests that the proposed procedure should inherit the null-versus-alternative separation property of the oracle statistic while avoiding any explicit characterization of the asymptotic distribution of the sample Fr\'echet mean. The following result formalizes this intuition. It shows that the feasible statistic behaves asymptotically as if the population Fr\'echet mean were known and that the resulting confidence region achieves asymptotically correct coverage.

\begin{proposition}\label{prp:bench}
Suppose that the assumptions of Theorem \ref{thm:COIN-var} hold for $q(\omega,W;\eta)=d^2(\omega,W)$ and $r_m=\sqrt m$. Then $\lim_{n \to \infty}\Prob(\omega_0 \in \mathcal{C}_{1-\alpha}) = 1-\alpha$. 
\end{proposition}

We close this section by providing some motivating examples of metric spaces and their associated Fr\'echet means.

\begin{example}[Euclidean data]\label{exm:euclidean}
Multivariate measurements take values in $\mathcal M=\mathbb R^r$, where $r$ may be large. Under the Euclidean metric $d(\bm u,\bm v)=\|\bm u-\bm v\|$, the Fr\'echet mean is the usual vector mean $\omega_0=\E[W]$, provided $\E[\|W\|^2]<\infty$. Thus, the squared-distance criterion also encompasses joint inference for multivariate means.
\end{example}

\begin{example}[Functional data]\label{exm:functional}
Functional observations describe trajectories over time or profiles over a spatial domain, as in growth studies, environmental monitoring, and biomedical imaging \citep{rams:05,hsin:15}. For a compact domain $\mathcal T\subset\mathbb R^r$, the space $L^2(\mathcal T)$ of square-integrable functions is a separable Hilbert space with metric
\[d_{L^2}(f,g)=\left[\int_{\mathcal T}\{f(t)-g(t)\}^2\,\mathrm dt\right]^{1/2}.\]
If $\E[\|W\|_{L^2}^2]<\infty$, its Fr\'echet mean is the mean function, with equality understood almost everywhere. More generally, $L^p(\mathcal T)$, $1\leq p<\infty$, is a separable Banach space under $d_{L^p}(f,g)=\{\int_{\mathcal T}|f(t)-g(t)|^p\,\mathrm dt\}^{1/p}$. The associated Fr\'echet criterion remains the expected squared metric distance, $\E[d_{L^p}^2(\omega,W)]$.
\end{example}

\begin{example}[Probability distributions]\label{exm:distributions}
Distribution-valued observations arise when each unit is represented by a population distribution, such as an income distribution or a joint distribution of cellular measurements. For univariate probability measures with finite second moments, the $2$-Wasserstein metric has the quantile representation \citep{ambr:08,pana:20}
\[d_{\mathcal W}(\mu,\nu)=\left[\int_0^1\{F_\mu^{-1}(u)-F_\nu^{-1}(u)\}^2\,\mathrm du\right]^{1/2},\]
where $F_\mu^{-1}$ and $F_\nu^{-1}$ are the corresponding quantile functions. This representation identifies the univariate Wasserstein space with a closed convex subset of $L^2(0,1)$. Under a finite second-moment condition in this metric, the Fr\'echet mean has quantile function $F_{\omega_0}^{-1}(u)=\E[F_W^{-1}(u)]$ almost everywhere.

For densities on $\mathbb R^d$, including multivariate distributions, the square-root map $f\mapsto\sqrt f$ can be used to represent the response space as  the nonnegative part of the unit sphere in $L^2(\mathbb R^d)$. Under the spherical normalization of the Fisher--Rao metric \citep{sriv:07,dai:22},
\[d_{\mathrm{FR}}(f,g)=\arccos\left\{\int_{\mathbb R^d}\sqrt{f(\bm u)g(\bm u)}\,\mathrm d\bm u\right\}.\]
Here the Fr\'echet mean corresponds to an intrinsic spherical mean of the square-root densities; the density can be recovered by simple squaring.

An alternative is to utilize the  Bayes--Hilbert geometry %
\citep{boog:14}. For strictly positive densities $f,g$ with respect to a fixed reference probability measure $\lambda$ on $\mathbb R^d$, assume $\log f,\log g\in L^2(\lambda)$ and define $\operatorname{clr}_\lambda(f)=\log f-\int\log f\,\mathrm d\lambda$. The induced metric is
\[d_{\mathrm{BH}}(f,g)=\|\operatorname{clr}_\lambda(f)-\operatorname{clr}_\lambda(g)\|_{L^2(\lambda)}.\]
This centered log-ratio representation extends the relative geometry of compositional data to univariate and multivariate densities.
\end{example}

\begin{example}[Symmetric positive-definite matrices]\label{exm:spd}
Symmetric positive-definite (SPD) $r \times r$  matrices in the space $\mathrm{Sym}_r^+$ represent covariance structures, diffusion tensors, and positive-definite kernels \citep{dryd:09,penn:06}. Common metrics in  $\mathrm{Sym}_r^+$ %
include the Frobenius, power, and Log-Euclidean metrics \citep{dryd:09,arsi:07},
\[
\begin{aligned}
d_F(A,B)&=\|A-B\|_F,\\
d_\alpha(A,B)&=|\alpha|^{-1}\|A^\alpha-B^\alpha\|_F,\qquad \alpha\neq0,\\
d_{\mathrm{LE}}(A,B)&=\|\log A-\log B\|_F,
\end{aligned}
\]
where powers and logarithms are defined spectrally. %
The Log-Cholesky metric \citep{lin:19:1} uses the Cholesky factors $A=C_A C_A^\top$ and $B=C_B C_B^\top$, with positive diagonals:
\[d_{\mathrm{LC}}^2(A,B)=\sum_{i>j}\{(C_A)_{ij}-(C_B)_{ij}\}^2+\sum_{i=1}^r\big[\log\{(C_A)_{ii}\}-\log\{(C_B)_{ii}\}\big]^2.\]
Another choice is the affine-invariant metric \citep{penn:06},
\[d_{\mathrm{AI}}(A,B)=\|\log(A^{-1/2}BA^{-1/2})\|_F.\]
It preserves distances under simultaneous congruence transformations $A\mapsto GAG^\top$ and $B\mapsto GBG^\top$ for nonsingular $G$.%
\end{example}

\begin{example}[Networks]\label{exm:networks}
Networks describe interactions among units, such as brain regions, individuals, or words in a text \citep{kola:14,seve:22}. An undirected network on a fixed set of $r$ nodes with nonnegative edge weights is represented by its graph Laplacian $L=D-A$, where $A$ is the symmetric adjacency matrix with zero diagonal and $D=\diag(A\bm 1)$. The space $\mathcal L_r$ of such matrices is a closed convex cone. Under the Frobenius metric $d_F(L_1,L_2)=\|L_1-L_2\|_F$, linear interpolation remains in $\mathcal L_r$, and the Fr\'echet mean is $\E[L]$ when $\E[\|L\|_F^2]<\infty$. Power metrics provide alternative comparisons through spectral transformations \citep{seve:22,mull:22:11}:
\[d_{F,\alpha}(L_1,L_2)=\|L_1^\alpha-L_2^\alpha\|_F,\qquad \alpha>0.\]
\end{example}

\begin{example}[Compositional data]\label{exm:compositions}
Compositional data, such as budget shares or relative abundances, take values in the simplex $\Delta^{d-1}=\{\bm y\in\mathbb R^d:y_j\geq0,\ \sum_{j=1}^d y_j=1\}$. The componentwise square-root transformation maps this simplex to the nonnegative orthant of the unit sphere \citep{scea:11,scea:14}. The induced arc-length metric is
\[d_g(\bm y,\bm v)=\arccos\left(\sum_{j=1}^d\sqrt{y_jv_j}\right).\]
For strictly positive compositions, the Aitchison metric \citep{aitc:86} measures relative differences through centered log-ratios. Writing $g(\bm y)=(\prod_{j=1}^d y_j)^{1/d}$ and $\operatorname{clr}(\bm y)=(\log\{y_j/g(\bm y)\})_{j=1}^d$, it is given by
\[d_A(\bm y,\bm v)=\|\operatorname{clr}(\bm y)-\operatorname{clr}(\bm v)\|.\]
The arc-length metric accommodates zero proportions, whereas Aitchison geometry treats changes in component ratios as the fundamental variation.
\end{example}

\begin{example}[Riemannian manifolds]\label{exm:manifolds}
On a connected Riemannian manifold $(\mathcal M,g)$, the geodesic distance is the infimum of curve lengths \citep{lee:18},
\[d_g(a,b)=\inf_{\gamma}\int_0^1\{g_{\gamma(t)}(\dot\gamma(t),\dot\gamma(t))\}^{1/2}\,\mathrm dt,\]
where the infimum is over piecewise smooth curves joining $a$ and $b$. Here, $g_x$ denotes the inner product induced by the Riemannian metric $g$ on the tangent space $T_x\mathcal M$, and $\dot \gamma (t) \in T_x\mathcal M$ is the velocity vector of $\gamma$ at $t$. The resulting Fr\'echet mean is the intrinsic mean \citep{bhat:03,bhat:05}. Examples include data located on  %
hyperspheres, %
tori, %
Lie groups, hyperbolic spaces or smooth strata of shape spaces %
\citep{lee:18,kend:09}. On the unit sphere, $d_g(\bm z_1,\bm z_2)=\arccos(\bm z_1^\top\bm z_2)$. Uniqueness of the intrinsic mean depends on both the geometry and the distribution of the observations.
\end{example}

\begin{example}[Phylogenetic trees]\label{exm:trees}
Phylogenetic trees encode evolutionary relationships through their topology and branch lengths. For unrooted trees on a fixed set of $r\geq4$ taxa, the Billera--Holmes--Vogtmann (BHV) space \citep{bill:01} represents each fully resolved topology by an orthant $[0,\infty)^{r-3}$ of internal-edge lengths. Orthants are joined along faces corresponding to trees obtained by contracting zero-length edges. The BHV distance is the length of the shortest path through these orthants and is informed by both topology and branch lengths. This space is complete and nonpositively curved in the CAT(0) sense, ensuring a unique Fr\'echet mean under a finite second-moment condition \citep{bill:01,stur:03}. %
\end{example}

\begin{example}[Random compact convex sets]\label{exm:sets}
Set-valued observations arise in partial identification, where incomplete information yields a set of admissible parameter values. Following \citet{kuri:25:2}, let $\mathcal K_R$ be the collection of nonempty compact convex subsets of the closed ball of radius $R<\infty$ centered at the origin in $\mathbb R^d$. Each $A\in\mathcal K_R$ is determined by its support function $h_A(\bm u)=\sup_{\bm a\in A}\bm u^\top\bm a$, $\bm u\in\mathbb S^{d-1}$. With $\sigma$ the uniform probability measure on $\mathbb S^{d-1}$, define
\[d_{\mathcal K}(A,B)=\left[\int_{\mathbb S^{d-1}}\{h_A(\bm u)-h_B(\bm u)\}^2\,\mathrm d\sigma(\bm u)\right]^{1/2}.\]
The support-function map embeds $\mathcal K_R$ as a closed convex subset of $L^2(\mathbb S^{d-1},\sigma)$. Under this metric, the Fr\'echet mean coincides with the Aumann mean, the set of expectations of all measurable selections from the random set $W$, and satisfies $h_{\omega_0}(\bm u)=\E[h_W(\bm u)]$ \citep{kuri:25:2}. The sample Fr\'echet mean is the Minkowski average $n^{-1}(W_1+\cdots+W_n)$, where $A+B=\{\bm a+\bm b:\bm a\in A,\bm b\in B\}$.
\end{example}

\section{General theory}\label{sec:gen}

\subsection{COIN statistic}\label{subsec:COIN-stat}
The preceding section used the Fr\'echet mean as a benchmark example to illustrate the COIN construction. We next  develop a general framework for inference on object-valued parameters defined through criterion-function minimization. The Fr\'echet mean is a special case, but the theory applies more broadly to a large class of population objects that admit a criterion-based characterization.
Let $(\mathcal M,d)$ be a separable metric space. %
Consider an i.i.d. sample $\{W_i\}_{i=1}^n$ of $W\in\mathcal M'$, where $\mathcal M'$ may be either $\mathcal M$ or $\mathcal M\times\mathbb R^r$. 

Let $q:\mathcal M\times\mathcal M'\times \Gamma\to\mathbb R$ be a measurable criterion function and define $Q(\omega;\eta_0)=\E[q(\omega,W;\eta_0)]$, where $\eta_0$ is a finite-dimensional nuisance parameter in a compact set $\Gamma$. For ease of exposition, we restrict attention to finite-dimensional nuisance parameters. The target object  of interest is 
\[
\omega_0=\argmin_{\omega\in\mathcal{M}}Q(\omega;\eta_0).
\]

The COIN construction combines a normalized fluctuation of the criterion function with the criterion gap that distinguishes the true object from fixed alternatives. Following the benchmark construction, assume that $m=m_n$ is such that  $m\to\infty$ and $m/n\to0$. For a candidate value $\omega\in \mathcal{M}$, define $\tilde{q}(\omega,W;\eta)=q(\omega,W;\eta)-Q(\omega;\eta)$ and the oracle statistic
\[
\check T_m(\omega)=\frac{r_m}{m}\sum_{i=1}^m\tilde{q}(\omega,W_i;\eta_0),
\]
where $r_m$ is a normalizing sequence for the criterion fluctuation. The asymptotic behavior of $\check T_m(\omega)$ depends on the choice of the normalization sequence $r_m$. Rather than imposing a specific rate, we allow $r_m$ to be determined flexibly %
and require only that the resulting empirical process satisfies a central limit theorem. The following high-level assumption provides sufficient conditions to ensure there is a suitable choice for the sequence $r_m$.

\begin{assumption}\label{ass:0} There exists a sequence of positive constants $r_m$ such that $r_m \to \infty$ and $r_m/m \to 0$ as $n \to \infty$, and for each $\omega \in \mathcal{M}$, 
\begin{itemize}
\item[(i)] ${r_m \over m}\max_{1 \leq i \leq m}|\tilde{q}(\omega,W_i;\eta_0)| \stackrel{\Prob}{\to} 0$,
\item[(ii)] ${r_m^2 \over m^2}\sum_{i=1}^m \tilde{q}(\omega, W_i;\eta_0)^2 \stackrel{\Prob}{\to} V(\omega) \in (0,\infty)$,
\item[(iii)] $\sup_m{r_m^2 \over m^2}\E[\max_{1 \leq i \leq m}\tilde{q}(\omega,W_i;\eta_0)^2]<\infty$. 
\end{itemize}
\end{assumption}

Assumption \ref{ass:0} establishes the asymptotic normality of the stochastic fluctuation component $\check T_m(\omega)$ for each fixed $\omega$. However, asymptotic normality alone is not sufficient for inference on the object parameter. The COIN construction relies on combining this fluctuation with a criterion-gap term that distinguishes the true object from alternatives. To formalize this separation, we require conditions governing the deterministic behavior of the criterion function and the existence of the associated minimizers. We write  $Q_n(\omega;\eta)=\frac1n\sum_{i=1}^n q(\omega,W_i;\eta)$ and denote by $\hat{\eta}$ an estimate of $\eta_0$ that is obtained from the full sample.

\begin{assumption}\label{ass:1} The criteria $Q(\omega;\eta_0)$ and $Q_n(\omega;\hat{\eta})$ have unique minimizers 
$\omega_0$ and $\hat{\omega}\in\mathcal M$,   
respectively.
\end{assumption}
Assumption \ref{ass:1} guarantees that both the population and empirical optimization problems are well defined and admit unique minimizers. This makes it possible  to utilize the criterion gap for uniquely identifying  the object parameter of interest. Define
\[
\tilde{T}_m(\omega)= \check{T}_m(\omega) + r_m\{Q(\omega;\eta_0) - Q(\omega_0;\eta_0)\}= {r_m \over m}\sum_{i=1}^m\{q(\omega,W_i;\eta_0) - Q(\omega_0;\eta_0)\}.
\]

\begin{proposition}\label{prp:pre}
Under Assumptions \ref{ass:0} and \ref{ass:1},  as $n\to\infty$, 
\[
\tilde{T}_m(\omega)
\begin{cases}
\leadsto N(0,V(\omega)),&\omega = \omega_0,\\
\stackrel{\Prob}{\to}\infty,&\omega \neq \omega_0.
\end{cases}
\]
\end{proposition}

Proposition \ref{prp:pre} establishes the fundamental separation property underlying COIN. The statistic $\tilde T_m(\omega)$ behaves qualitatively differently depending on whether the candidate object coincides with the true minimizer. At $\omega=\omega_0$, the criterion gap vanishes and the statistic reduces asymptotically to a centered Gaussian fluctuation. In contrast, for any fixed alternative $\omega\neq\omega_0$, the positive criterion gap is amplified by the normalization $r_m$, causing the statistic to diverge. Thus inference can be based on the criterion function itself. %

Our goal is to translate this oracle separation property into a feasible inference procedure. Since both the nuisance parameter $\eta_0$ and the population minimizer $\omega_0$ are unknown, the oracle statistic must be replaced by a plug-in counterpart. Define
\[
T_{m,n}(\omega)=\frac{r_m}{m}\sum_{i=1}^m\{q(\omega,W_i;\hat{\eta})-Q_n(\hat\omega;\hat\eta)\}.
\]
The use of the intermediate sequence $m$, satisfying $m\to\infty$ and $m/n\to0$, separates the stochastic fluctuation of the statistic from the plug-in errors arising from the estimation of $\eta_0$ and $\omega_0$. Consequently, valid inference can be obtained without requiring a limiting distribution for the estimator $\hat\omega$. The following assumption formalizes the negligibility of these plug-in errors.

\begin{assumption}\label{ass:2}\quad
As $n \to \infty$, 
\begin{itemize}
\item[(i)] ${r_m \over m}\sum_{i=1}^m\{q(\omega,W_i;\hat{\eta}) - q(\omega, W_i;\eta_0)\} \stackrel{\Prob}{\to} 0$ for each $\omega \in \mathcal{M}$, 
\item[(ii)] ${r_m \over n}\sum_{i=1}^n\{q(\hat{\omega},W_i;\hat{\eta}) - q(\omega_0, W_i;\eta_0)\} \stackrel{\Prob}{\to} 0$,
\item[(iii)] ${r_m \over n}\sum_{i=1}^n \tilde{q}(\omega_0, W_i;\eta_0) \stackrel{\Prob}{\to} 0$. 
\end{itemize}
\end{assumption}
Assumption \ref{ass:2} formalizes the negligibility of the plug-in errors arising from the estimation of the nuisance parameter and the object minimizer. Assumption \ref{ass:2}(i) controls the effect of replacing the unknown nuisance parameter $\eta_0$ by its estimator $\hat\eta$ in the localized empirical process. Assumptions \ref{ass:2}(ii) and (iii) together imply $r_m\{Q_n(\hat\omega;\hat\eta)-Q(\omega_0;\eta_0)\}=o_{\Prob}(1)$, so that estimation of the centering term is negligible at the inference scale $r_m$. These conditions imply that the feasible statistic inherits the same asymptotic behavior as the oracle statistic.

\begin{proposition}\label{prp:test-stat-lim}
Under Assumptions \ref{ass:0}--\ref{ass:2},  %
\begin{itemize}
\item[(i)] For each $\omega \in \mathcal{M}$, $T_{m,n}(\omega) = \tilde{T}_m(\omega) + o_{\Prob}(1)$ as $n \to \infty$ and hence 
\[
T_{m,n}(\omega)
\begin{cases}
\leadsto N(0,V(\omega)),&\omega = \omega_0,\\
\stackrel{\Prob}{\to}\infty,&\omega \neq \omega_0,
\end{cases}
\quad \text{as $n \to \infty$}.
\] 
\item[(ii)] If additionally ${r_m \over m}\sum_{i=1}^m\{q(\hat{\omega},W_i;\hat{\eta}) - q(\omega_0, W_i;\eta_0)\} \stackrel{\Prob}{\to} 0$, then \newline 
$T_{m,n}(\hat{\omega}) = \tilde{T}_m(\omega_0) + o_{\Prob}(1)$ as $n \to \infty$.
\end{itemize}
\end{proposition}

Proposition \ref{prp:test-stat-lim} is the key reduction result underlying COIN. It shows that the feasible statistic inherits the oracle separation property in Proposition \ref{prp:pre}. In particular, inference requires only that the plug-in errors be negligible at the scale $r_m$, rather than a limiting distribution for $\hat\omega$.

\subsection{Variance estimation}
If we additionally impose the following conditions, the asymptotic variance can be estimated using the full sample, while the COIN statistic continues to use the intermediate sample of size $m$. %

\begin{assumption}\label{ass:COIN-var}
As $n\to\infty$,
\begin{itemize}
\item[(i)] $\frac{r_m^2}{nm}\sum_{i=1}^n\{q(\omega_0,W_i;\eta_0)-Q_n(\omega_0;\eta_0)\}^2\stackrel{\Prob}{\to}V(\omega_0)\in(0,\infty)$.
\item[(ii)] $\frac{r_m^2}{nm}\sum_{i=1}^n\{q(\hat{\omega},W_i;\hat{\eta})-q(\omega_0,W_i;\eta_0)\}^2\stackrel{\Prob}{\to}0$.
\end{itemize}
\end{assumption}

Condition (i) requires consistency of the oracle variance estimator, while condition (ii) controls the effect of estimating the target and nuisance parameters through the average squared error in the fitted criterion values. For the pointwise results for Fr\'echet means and medians, and the global and local Fr\'echet regression discussed in Section \ref{sec:app}, it can be shown that Assumption \ref{ass:COIN-var} holds under the corresponding conditions as specified for each result.

\begin{corollary}\label{cor:COIN-var}
Under  Assumption \ref{ass:COIN-var}, 
\[\hat V_n=\frac{r_m^2}{nm}\sum_{i=1}^n\{q(\hat{\omega},W_i;\hat{\eta})-Q_n(\hat{\omega};\hat{\eta})\}^2\stackrel{\Prob}{\to}V(\omega_0).\]
\end{corollary}

Define the $(1-\alpha)$ confidence region for $\omega_0$ as 
\[\mathcal C_{1-\alpha}=\{\omega\in\mathcal M: T_{m,n}(\omega) \leq z_{1-\alpha}\hat V_n^{1/2}\},\]
where $z_{1-\alpha}$ is the $(1-\alpha)$-quantile of the standard normal random variable. The confidence region $\mathcal{C}_{1-\alpha}$ admits a natural interpretation: it collects all points whose objective values cannot be statistically distinguished from that of the true minimizer at level $\alpha$. In this sense, it provides an intrinsic characterization of uncertainty for $\omega_0$ that respects the geometry of the underlying space.

Corollary \ref{cor:COIN-var} and the results in Section \ref{subsec:COIN-stat} establish the asymptotic validity of the confidence region $\mathcal C_{1-\alpha}$. 
\begin{theorem}\label{thm:COIN-var}
Under Assumptions \ref{ass:0}--\ref{ass:COIN-var},  $\lim_{n\to\infty}\Prob(\omega_0\in\mathcal C_{1-\alpha})=1-\alpha$. 
\end{theorem}

Theorem \ref{thm:COIN-var} is the main coverage result for COIN. It shows that the confidence region achieves asymptotically correct coverage without requiring an asymptotic distribution for the object estimator $\hat\omega$. The object estimator enters only through plug-in quantities, whose first-order effects are controlled by the preceding assumptions and the scale separation reflected  by  $m/n\to0$. Thus the procedure remains intrinsic and criterion-based.

\begin{remark}[Criterion varying with $m$]\label{rem:qm}
The preceding theory is stated for a criterion function that does not depend on $m$. For applications such as local Fr\'echet regression in Section \ref{subsec:LFR}, it is useful to allow both a sequence of criteria $q_m$ and a sequence of intermediate nuisance parameters $\eta_{0,m}$ that converges to $\eta_0$. For such scenarios, we additionally assume the following condition.

\begin{assumption}\label{ass:4} For every fixed bounded nonempty set $\mathcal{B} \subset \mathcal{M}$, there exist sequences $\eta_{0,m} \to \eta_0$ and $\rho_m\to0$ such that $r_m\rho_m\to0$ and
\[
\sup_{\omega\in\mathcal B}|\tilde{Q}_m(\omega;\eta_{0,m})-\tilde{Q}_\infty(\omega;\eta_0)|=O(\rho_m),
\]
where $\tilde{Q}_m(\omega;\eta_{0,m})=\E[q_m(\omega,W;\eta_{0,m})]$ and $\tilde{Q}_\infty(\omega;\eta_0)=\lim_{m\to\infty}\tilde{Q}_m(\omega;\eta_{0,m})$. The limiting criterion $\tilde{Q}_\infty(\cdot;\eta_0)$ admits a unique minimizer $\omega_\infty$.
\end{assumption}

Let $\omega_m=\mathrm{argmin}_{\omega\in\mathcal M}
\tilde{Q}_m(\omega;\eta_{0,m})$. Under Assumption \ref{ass:4}, $\omega_m$ is an intermediate object and the parameter of interest is $\omega_\infty$. The results of this section continue to hold with $\omega_\infty$ as the target, provided Assumptions \ref{ass:0}--\ref{ass:COIN-var} are formulated for the sequences $q_m$ and $\eta_{0,m}$ and interpreted relative to the limiting criterion $\tilde Q_\infty$. The condition $r_m\rho_m\to0$ ensures that the difference between $\tilde Q_m$ and $\tilde Q_\infty$ is negligible at the COIN inference scale. In particular, Propositions \ref{prp:pre}, \ref{prp:test-stat-lim}, Corollary \ref{cor:COIN-var}, and Theorem \ref{thm:COIN-var} remain valid with $\omega_\infty$ as the target parameter. The same extension applies to the multiplier-bootstrap procedure presented below.
\end{remark}

\subsection{Bootstrap} \label{sec:boot}

The COIN statistic can also be calibrated by a Gaussian multiplier bootstrap. %
For independent standard normal random variables $\{\xi_i\}_{i=1}^m$ that are independent of the data, let 
\[
T_{m,n}^*(\omega)=\frac{r_m}{m}\sum_{i=1}^m \xi_i \{q(\omega,W_i;\hat{\eta}) -Q_n(\hat{\omega};\hat{\eta})\}.
\]
An extension to more general multiplier weights is also possible. %
To establish the validity of the bootstrap approximation, we impose the following condition.

\begin{assumption}\label{ass:3}
As $n\to\infty$, $\frac{r_m^2}{m^2}\sum_{i=1}^m \{q(\hat{\omega},W_i;\hat{\eta}) -q(\omega_0,W_i;\eta_0)\}^2 \stackrel{\Prob}{\to}0$.
\end{assumption}

This assumption ensures that the multiplier process evaluated at the estimated object and nuisance parameter is asymptotically equivalent to the  oracle counterpart.

\begin{proposition}%
\label{prp:CR-boot}
Under Assumptions \ref{ass:0}, \ref{ass:1},
\ref{ass:2}(ii), (iii), and \ref{ass:3}, as $n\to\infty$,
\[
\sup_{t\in\mathbb R} \left|
\Prob(\tilde T_m(\omega_0)\le t)-\Prob(\left. T_{m,n}^*(\hat{\omega}) \le t\ \right| \{W_i\}_{i=1}^n)\right| \stackrel{\Prob}{\to}0.
\]
\end{proposition}

With Gaussian multipliers, $T_{m,n}^*(\hat\omega)$ is centered Gaussian conditional on the data. Its conditional $(1-\alpha)$-quantile can therefore be computed directly as
\[\hat c_{1-\alpha}=z_{1-\alpha}\left[\frac{r_m^2}{m^2}\sum_{i=1}^m\{q(\hat\omega,W_i;\hat\eta)-Q_n(\hat\omega;\hat\eta)\}^2\right]^{1/2}.\]
The corresponding confidence region is $\mathcal C^*_{1-\alpha}=\{\omega\in\mathcal M:T_{m,n}(\omega)\leq\hat c_{1-\alpha}\}$. The following theorem establishes its asymptotic coverage.

\begin{theorem}\label{thm:CR-boot}
Under Assumptions \ref{ass:0}--\ref{ass:2} and \ref{ass:3},  $\lim_{n\to\infty} \Prob(\omega_0\in\mathcal C^*_{1-\alpha}) = 1-\alpha$.
\end{theorem}

For pointwise inference, the two calibrations differ in the variance estimate: the Gaussian multiplier construction uses criterion values from the working sample, whereas Corollary~\ref{cor:COIN-var} uses the full sample. The former relies on the working-sample error condition in Assumption~\ref{ass:3} and the latter on  the variance conditions in Assumption~\ref{ass:COIN-var}. The multiplier construction also extends to uniform inference in Section~\ref{subsec:GFR}. %

\section{Applications of the general theory in specific scenarios}\label{sec:app}

We now illustrate how the general COIN theory applies to several object-valued inference problems that are highly relevant for applications.  In each scenario, the target object  of interest is characterized as the minimizer of a population criterion function, and the COIN confidence region is obtained by specifying the corresponding criterion $q$, nuisance parameter $\eta$, and normalization $r_m$. Verification of the high-level assumptions reduces to standard convergence-rate bounds for the associated object estimator and moment conditions for the respective criterion. Throughout this section, we assume that all $\mathcal{M}$-valued random objects are supported on a bounded subset $\mathcal{M}_0 \subset \mathcal{M}$. All   proofs are collected in Appendix~\ref{app:app}. 

\subsection{Fr\'echet medians and means}\label{subsec:F-mean}

Let $W$ be an $\mathcal M$-valued random object. For $p\in\{1,2\}$, define $m_{\oplus,p}=\mathrm{argmin}_{\omega\in\mathcal M}
Q^{(p)}(\omega)$ with $Q^{(p)}(\omega)=\E[d^p(\omega,W)]$. The corresponding empirical minimizer is $\hat{m}_{\oplus,p}=\mathrm{argmin}_{\omega\in\mathcal M}Q_n^{(p)}(\omega)$ with $Q_n^{(p)}(\omega)=\frac1n\sum_{i=1}^n d^p(\omega,W_i)$. The cases $p=1$ and $p=2$ correspond to the Fr\'echet median and Fr\'echet mean, respectively. This conforms with our  general framework for 
\[
q(\omega,W;\eta)=d^p(\omega,W),
\qquad
\eta_0=\varnothing,
\qquad
r_m=\sqrt m.
\]
Verification of the high-level assumptions is immediate except for the convergence rate of the empirical Fr\'echet median or mean. The following result is therefore a direct consequence of Theorem \ref{thm:COIN-var}.
\begin{proposition}\label{prp:FM-inf}
Suppose that $m_{\oplus,p}$ and $\hat m_{\oplus,p}$ are uniquely defined, $\Var(d^p(\omega,W))>0$ for each $\omega\in\mathcal M$, and that for some $\beta>1$,
\[
d(\hat{m}_{\oplus,p},m_{\oplus,p})=O_{\Prob}\!\left(n^{-1/\{2(\beta-1)\}}\right),\qquad \frac1m+\frac{m}{n^{\min\{1,1/(\beta-1)\}}}\to0.
\]
Then $\lim_{n\to\infty}\Prob(m_{\oplus,p}\in\mathcal C_{1-\alpha})=1-\alpha$.
\end{proposition}
The proposition remains valid even in settings where the empirical Fr\'echet mean exhibits nonstandard asymptotic behavior, including smeary regimes on manifolds (cf. \cite{ElHu19}). Under the stated boundedness, uniqueness and variance conditions, the requirement on the estimator is
a bound on the convergence rate for $\hat{m}_{\oplus,p}$; no quadratic expansion of $Q^{(p)}$ around $m_{\oplus,p}$, local coordinate representation or nonsingularity condition is needed. Existing results for Fr\'echet means and medians can therefore be used directly to verify the assumptions.

\subsubsection{Two-sample testing}\label{subsec:F-mean-2S}

The confidence region developed above can also be used to compare Fr\'echet medians or means across populations. Let $Z$ be another $\mathcal M$-valued random object, and let $\{Z_i\}_{i=1}^{n_1}$ be an i.i.d. sample from its distribution. For $p\in\{1,2\}$, define $m'_{\oplus,p}=\mathrm{argmin}_{\omega\in\mathcal M}\E[d^p(\omega,Z)]$ with empirical counterpart $\hat m'_{\oplus,p}=\mathrm{argmin}_{\omega\in\mathcal M}\frac1{n_1}\sum_{i=1}^{n_1}d^p(\omega,Z_i)$. We consider the hypothesis
\[
\mathbb H_0:m_{\oplus,p}=m'_{\oplus,p}\qquad\text{versus}\qquad\mathbb H_1:m_{\oplus,p}\neq m'_{\oplus,p}.
\]
The proposed test evaluates the COIN statistic at the estimated Fr\'echet center of the second sample and rejects the null for large positive values of $T_{m,n}(\hat m'_{\oplus,p})$.
\begin{proposition}\label{prp:TST}
Under the assumptions of Proposition \ref{prp:FM-inf}, if additionally  $\frac{n_1}{n+n_1}\to \rho\in(0,1)$ and $d\!\left(\hat m'_{\oplus,p},m'_{\oplus,p}\right)=O_{\Prob}(n_1^{-1/\{2(\beta-1)\}})$, then 
\[
\lim_{n\to\infty}\Prob\!\left(T_{m,n}(\hat m'_{\oplus,p})> z_{1-\alpha}\hat V_n^{1/2}\right)=
\begin{cases}
\alpha,
&
\text{under }\mathbb H_0,
\\[0.2cm]
1,
&
\text{under }\mathbb H_1.
\end{cases}
\]
\end{proposition}

The proposition follows directly from the separation property of Proposition \ref{prp:test-stat-lim}. Under the null hypothesis, $m_{\oplus,p}=m'_{\oplus,p}$, so the statistic evaluated at $\hat m'_{\oplus,p}$ behaves asymptotically like the null statistic at the true Fr\'echet center. Under the alternative, the criterion gap remains strictly positive and the test statistic diverges, yielding consistency.

The same argument can be used to test equality between Fr\'echet means and medians computed from the same population or from different populations, as well as to conduct two-sample tests  for conditional Fr\'echet means as discussed in Section \ref{subsec:LFR}.

\subsection{Global Fr\'echet regression}\label{subsec:GFR}
We now consider inference for the global Fr\'echet regression function of \cite{mull:19:6}. Let $W= (Y,X) \in \mathcal{M} \times \mathcal{X}$ where $\mathcal{X} \subset \mathbb R^r$ is a bounded set. The global Fr\'echet regression function is defined by
\[
m_\oplus(x)=\argmin_{\omega\in\mathcal M}Q(\omega;\eta_0),\quad Q(\omega;\eta_0)=\E[w(x,X;\eta_0)d^2(\omega,Y)],
\]
where $w(x,X;\eta_0)=1+(x-\mu_0)^\top \Sigma_0^{-1}(X - \mu_0)$ with $x \in \mathcal{X}$ and the nuisance parameters are $\eta_0=(\mu_0,\Sigma_0)=(\E[X],\Var(X))$. Here  we set $r_m=\sqrt m$ and
\[
q(\omega,W;\eta)=w(x,X;\eta)d^2(\omega,Y),\quad \eta=(\mu,\Sigma) \in \Gamma \subset \mathbb R^r \times \mathrm{Sym}_r^+.
\]
The nuisance parameters are estimated by $\hat\eta=(\hat\mu,\hat\Sigma)$, where $\hat\mu=\frac1n\sum_{i=1}^n X_i$ and $\hat\Sigma=\frac1n\sum_{i=1}^n(X_i-\hat\mu)(X_i-\hat\mu)^\top$. The empirical criterion is then 
\[
Q_n(\omega;\hat\eta)
=
\frac1n
\sum_{i=1}^n
w(x,X_i;\hat\eta)d^2(\omega,Y_i),
\]
and hence
$\omega_0=m_\oplus(x)$, and $\hat\omega=\hat m_\oplus(x) = \mathrm{argmin}_{\omega\in\mathcal M} Q_n(\omega;\hat\eta)$. 

The global Fr\'echet regression estimator is defined through a criterion-function minimization problem and therefore falls directly within the COIN framework. Consequently, inference follows immediately once a convergence-rate bound for $\hat m_\oplus(x)$ is available.

\begin{proposition}\label{prp:GFR:inf}
Assume that  $m_\oplus(x)$ and $\hat m_\oplus(x)$ are uniquely defined; \newline $\Var(w(x,X;\eta_0)d^2(\omega,Y))>0$ for each $\omega \in \mathcal{M}$; for some $\beta>1$, ${1 \over m} +  {m \over n^{\min\{1,1/(\beta-1)\}}} \to 0$;  and $d(\hat{m}_\oplus(x), m_\oplus(x)) = O_{\Prob}(n^{-{1 \over 2(\beta-1)}})$ as $n \to \infty$. Then  $\lim_{n \to \infty}\Prob(m_\oplus(x) \in \mathcal{C}_{1-\alpha}) = 1-\alpha$. 
\end{proposition}

Proposition \ref{prp:GFR:inf} shows that valid inference for the global Fr\'echet regression function can be obtained without deriving the asymptotic distribution of $\hat m_\oplus(x)$, requiring  a convergence-rate bound rather than a limiting distribution for the estimator. Therefore it remains applicable in settings where the objective function is locally degenerate or where standard quadratic approximations fail. Existing convergence results for global Fr\'echet regression estimators, such as those in \cite{mull:19:6}, can be used directly to verify the required rate condition.

\subsubsection{Uniform confidence region}
We next extend the COIN framework to construct uniform confidence regions for the global Fr\'echet regression function over a compact set $\mathcal{I}\subset\mathcal{X}$. %
Uniform inference requires controlling the stochastic process jointly over $x\in \mathcal{I}$. To this end, we combine the COIN statistic with an intermediate Gaussian approximation and multiplier bootstrap arguments. For some constants $C>0$ and $\gamma>0$, define 
\[
M_\gamma(\mathcal{I})=\{m(\cdot): \mathcal{I} \to \mathcal{M}\ |\ d(m(x_1),m(x_2))\leq C\|x_1-x_2\|^{\gamma},\ x_1,x_2 \in \mathcal{I}\}. 
\]
The class $M_\gamma(\mathcal{I})$ consists of $\gamma$-H\"older continuous object-valued functions on $\mathcal I$. We impose $m_\oplus(\cdot)\in M_\gamma(\mathcal I)$ directly below; $\gamma=1$ corresponds to Lipschitz continuity. This is distinct from the criterion-growth condition (U2) of \cite{mull:19:6}. The restriction to $M_\gamma(\mathcal I)$ allows us to control the complexity of the regression function class in the uniform approximation.

The following assumption imposes uniform identification, nondegenerate variability, and a uniform convergence-rate condition for the global Fr\'echet regression (GFR) estimator.
\begin{assumption}\label{ass:GFR-unif1}\quad 
\begin{itemize}
\item[(i)] The GFR function $m_\oplus(\cdot)$ and the GFR estimator $\hat{m}_\oplus(\cdot)$ are well-defined for all $x \in \mathcal{I}$. Additionally, $m_\oplus(\cdot) \in M_\gamma(\mathcal{I})$ and one has for any $\varepsilon>0$
\[
\inf_{x \in \mathcal{I}}\inf_{d(\omega, m_\oplus(x))>\varepsilon}\{\E[w(x,X;\eta_0)d^2(\omega,Y)]-\E[w(x,X;\eta_0)d^2(m_\oplus(x),Y)]\}>0.
\]
\item[(ii)] $\inf_{x \in \mathcal{I}}V(x)>0$ where $V(x)=\Var(w(x,X;\eta_0)d^2(m_\oplus(x),Y))$.
\item[(iii)] As $n \to \infty$, ${1 \over m}  + {m \over n^{\min\{1, 1/(\beta'-1)\}}} \to 0$ and $\sup_{x \in \mathcal{I}}d(\hat{m}_\oplus(x), m_\oplus(x)) = O_{\Prob}(n^{-{1 \over 2(\beta'-1)}})$ for some constant $\beta'>1$.
\end{itemize}
\end{assumption}
Assumption \ref{ass:GFR-unif1} extends the conditions of Proposition \ref{prp:GFR:inf} from pointwise to uniform inference:  Assumption \ref{ass:GFR-unif1} (i) imposes uniform identification of the regression function over $\mathcal I$, while the H\"older restriction controls the complexity of the function class;  Assumption \ref{ass:GFR-unif1} (ii) rules out local degeneracy of the criterion fluctuation process; Assumption \ref{ass:GFR-unif1} (iii) requires a uniform convergence-rate bound for the global Fr\'echet regression estimator.

Under these conditions, we consider the following COIN statistics indexed by $x\in\mathcal{I}$:
\begin{align*}
\tilde T_m(\omega;x)&=\frac1{\sqrt m}\sum_{i=1}^m\{w(x,X_i;\eta_0)d^2(\omega,Y_i)-Q(m_\oplus(x);\eta_0)\},\\
T_{m,n}(\omega;x)&=\frac1{\sqrt m}\sum_{i=1}^m\{w(x,X_i;\hat\eta)d^2(\omega,Y_i)-Q_n(\hat m_\oplus(x);\hat\eta)\},\\
T_{m,n}^{*}(\omega;x)&=\frac1{\sqrt m}\sum_{i=1}^m\xi_i\{w(x,X_i;\hat\eta)d^2(\omega,Y_i)-Q_n(\hat m_\oplus(x);\hat\eta)\},
\end{align*}
where $\{\xi_i\}_{i=1}^m$ are independent standard normal random variables that are independent of the data. The next result shows that the Gaussian multiplier bootstrap consistently
approximates the distribution of the self-normalized oracle COIN
process uniformly over $\mathcal{I}$. Let
\[
\hat V(x)=\frac1n\sum_{i=1}^n\left\{w(x,X_i;\hat\eta)d^2(\hat m_\oplus(x),Y_i)-Q_n(\hat m_\oplus(x);\hat\eta)\right\}^2.
\]
\begin{proposition}\label{prp:GFR-unif}
Under Assumption \ref{ass:GFR-unif1}, as $n \to \infty$, 
\begin{align*}
\sup_{t \in \mathbb{R}}\left|\Prob\left(\sup_{x \in \mathcal{I}}{\tilde{T}_m(m_\oplus(x);x) \over V^{1/2}(x)} \leq t\right)-\Prob\left(\left.\sup_{x \in \mathcal{I}}{T_{m,n}^{*}(\hat{m}_\oplus(x);x) \over \hat{V}^{1/2}(x)} \leq t\right|\{W_i\}_{i=1}^n\right)\right| \stackrel{\Prob}{\to} 0.
\end{align*} 
\end{proposition}
Proposition \ref{prp:GFR-unif} establishes a uniform bootstrap
approximation for the self-normalized COIN process. Let $\hat{\mathfrak c}_{1-\alpha}$ denote the $(1-\alpha)$-quantile of $\sup_{x\in\mathcal I}\{T_{m,n}^{*}(\hat m_\oplus(x);x)/\hat V^{1/2}(x)\}$ conditional on the data. The $(1-\alpha)$ uniform confidence region for $m_\oplus(\cdot)$ over $x \in \mathcal{I}$ is %
\[
\mathfrak{C}_{1-\alpha}(x) = \{\omega \in \mathcal{M}: T_{m,n}(\omega;x) \leq \hat{\mathfrak{c}}_{1-\alpha}\hat{V}^{1/2}(x)\}\quad \text{for $x \in \mathcal{I}$}. 
\]
The confidence region $\mathfrak C_{1-\alpha}(x)$ collects all objects whose criterion values cannot be distinguished from that of the true regression function uniformly over the index set $\mathcal I$. The following result establishes the asymptotic validity of this uniform confidence region.
\begin{proposition}\label{prp:GFR-unif-boot}
Under  Assumption \ref{ass:GFR-unif1}, 
\[
\lim_{n \to \infty}\Prob\left(m_\oplus(x) \in \mathfrak{C}_{1-\alpha}(x)\ \text{for all $x \in \mathcal{I}$}\right) = 1-\alpha. 
\]
\end{proposition}
Proposition \ref{prp:GFR-unif-boot} provides the uniform analogue of Proposition \ref{prp:GFR:inf}. It shows that the collection of confidence regions achieves asymptotically correct simultaneous coverage over $\mathcal{I}$. As in the pointwise case, no asymptotic distribution for $\hat m_\oplus(\cdot)$ is required; the result uses Assumption~\ref{ass:GFR-unif1}, notably the uniform convergence-rate bound in part (iii).

\subsection{Local Fr\'echet regression}\label{subsec:LFR}
We next consider local Fr\'echet regression, which targets the conditional Fr\'echet mean at a fixed covariate value $x$. This is a highly relevant  example for data analysis,  and it comes with the challenge that  the criterion depends on the intermediate sample size $m$ through the bandwidth $h_m$, and therefore requires  the extension discussed in Remark \ref{rem:qm}. Let $W=(Y,X)\in\mathcal M\times\mathcal X$, where $\mathcal X\subset\mathbb R$ is compact. The target object  is
\[
\ell_\oplus(x)=\argmin_{\omega\in\mathcal M}\E[d^2(\omega,Y)|X=x].
\]
Let $h_m\to0$ be a deterministic bandwidth sequence and $K_h(u)=h^{-1}K(u/h)$ where $K:\mathbb R \to \mathbb R$ is a kernel function. All limits are for diverging $m=m_n$, and $h_m=h_{m(n)}$ denotes the bandwidth sequence in dependence on the sample size $n$. Sections~\ref{sec:sim} and~\ref{sec:data} abbreviate it as $h$. Define
\[
w_{h_m}(x,X_i;\eta)
=
\left\{\eta_2-\eta_1\left({X_i-x \over h_m}\right)\right\}K_{h_m}(X_i-x),
\quad
\eta=(\eta_1,\eta_2) \in \Gamma \subset \mathbb R\times (0,\infty),
\]
where $x \in \mathcal{X}$, $\eta_0=\lim_{m \to \infty}\eta_{0,m}$, $\eta_{0,m}=(h_m\mu_1/\sigma_0^2,\mu_2/\sigma_0^2)$, $\mu_j=\E[K_{h_m}(X-x)(X-x)^j]$, and $\sigma_0^2=\mu_0\mu_2-\mu_1^2$.
The nuisance parameters are estimated by
\[
\hat\eta=(h_m\hat\mu_1/\hat\sigma_0^2, \hat{\mu}_2/\hat{\sigma}_0^2),
\qquad
\hat\mu_j=\frac1n\sum_{i=1}^nK_{h_m}(X_i-x)(X_i-x)^j,
\qquad
\hat\sigma_0^2=\hat\mu_0\hat\mu_2-\hat\mu_1^2.
\]
This fits the $m$-varying extension of the COIN framework with
\[
r_m=\sqrt{mh_m},
\qquad
q_m(\omega,W_i;\eta)
=
w_{h_m}(x,X_i;\eta)d^2(\omega,Y_i)
\]
and limiting criterion $\tilde{Q}_\infty(\omega;\eta_0)=\E[d^2(\omega,Y)|X=x]$ so that
\[
\omega_\infty=\ell_\oplus(x),
\qquad
\hat\omega=\hat\ell_\oplus(x)=\argmin_{\omega\in\mathcal M}\frac1n\sum_{i=1}^n w_{h_m}(x,X_i;\hat\eta)d^2(\omega,Y_i).
\]

Denote by $F_{Y|X=x}$ and $F_{X|Y=y}$  the conditional laws of $Y$ given $X=x$ and of $X$ given $Y=y$, respectively. We impose the following assumption, which is standard for local Fr\'echet regression; see, for example, \cite{mull:19:6}. 

\begin{assumption}\label{ass:LFR-model}\quad
\begin{itemize}
\item[(i)] The distribution of $X$ has the density function $f_X$ such that $f_X(x)>0$ and $f_X$ is twice continuously differentiable in a neighborhood of $x$.
\item[(ii)] The conditional densities $g_y$ of $X|Y=y$ exist and are twice continuously differentiable for all $y \in \mathcal{M}$, and $\sup_{x,y}|g''_y(x)|<\infty$. Additionally, for any open $U \subset \mathcal{M}$, $\int_U dF_{Y|X=x}(y)$ is continuous as a function of $x$.
\item[(iii)] The kernel function $K$ is a bounded probability density function around zero and supported on $[-1,1]$. 
\end{itemize}
\end{assumption}

The next result extends Theorem \ref{thm:COIN-var} to the $m$-varying  case discussed  in Remark \ref{rem:qm}. The rate restrictions below ensure that the smoothing bias, stochastic fluctuation, and plug-in errors are all controlled on the COIN scale.

\begin{proposition}\label{prp:LFR:inf}
Suppose that $\ell_\oplus(x)$ and $\hat{\ell}_\oplus(x)$ are uniquely defined, and that  Assumption \ref{ass:LFR-model} and additionally the following assumptions hold:
\begin{itemize}
\item[(i)] For each $\omega \in \mathcal{M}$, 
\[
{\int (\kappa_2-\kappa_1 u)^2K^2(u)du \over (\kappa_0\kappa_2-\kappa_1^2)^2}\E[d^4(\omega, Y_1)|X_1=x]>0,\quad \kappa_r = \int z^rK(z)dz; 
\]
\item[(ii)] As $n \to \infty$,  
\begin{align*}
&\max\left\{m^{-1}, (mh_m)^{-1},  mh_m^{\min\{5, {4 \over \beta-1} + 1\}},  mn^{-1}, mn^{-{1 \over \beta-1}}h_m^{1-{1 \over \beta-1}},\right.\\
&\left. \qquad \qquad  \ n^{2 \over p}h_m^{{2 \over p} + {4 \over \beta-1}-1}, n^{{2 \over p}-1}h_m^{{2 \over p}-2}, n^{{2 \over p}-{1 \over \beta-1}}h_m^{{2 \over p}-{1 \over \beta-1}-1}\right\} \to 0  
\end{align*}
and $d(\hat{\ell}_\oplus(x), \ell_\oplus(x)) = O_{\Prob}(h_m^{{2 \over \beta-1}} +(nh_m)^{-{1 \over 2(\beta-1)}})$ for some constants $p>2$ and $\beta>1$.
\end{itemize}
Then $\lim_{n \to \infty}\Prob(\ell_\oplus(x) \in \mathcal{C}_{1-\alpha}) = 1-\alpha$. 
\end{proposition}

\begin{corollary}\label{cor:LFR-bandwidth}
For a deterministic grid of bandwidths  $\mathcal H_n=\{h_{n,1},\ldots,h_{n,J}\}$, where $J$ is fixed, suppose the assumptions of Proposition~\ref{prp:LFR:inf} hold for each sequence $h_m=h_{n,j}$ and the full-sample estimator. Select $\hat h\in\mathcal H_n$ using the full data and, possibly, auxiliary randomization. Independently of the data and this randomization, draw $I_m$ uniformly from all subsets of $\{1,\ldots,n\}$ of size $m$. Let $\mathcal C_{1-\alpha}(\hat h)$ be the COIN region using the selected bandwidth, the full-sample regression and nuisance estimates, the statistic summed over $i\in I_m$, and the full-sample variance estimator in Corollary~\ref{cor:COIN-var}. Then
\[\lim_{n\to\infty}\Prob(\ell_\oplus(x)\in\mathcal C_{1-\alpha}(\hat h))=1-\alpha.\]
\end{corollary}
Corollary~\ref{cor:LFR-bandwidth} permits cross-validation over a fixed finite number of candidate bandwidth sequences satisfying the stated conditions. The proof in Appendix~\ref{app:LFR-bandwidth} conditions on the full data and uses the independent selection of the working subsample; consistency of the bandwidth selector for a particular grid point is not required.

\section{Simulations}\label{sec:sim}

We study COIN confidence regions for global Fr\'echet regression of networks under the Frobenius metric and local Fr\'echet regression of univariate distributions under the Wasserstein metric. The network model describes changes in community structure, while the distributional model allows location and spread to vary nonlinearly with a predictor. In both settings, we examine coverage of the regression target, concentration of the confidence regions, and rejection of alternatives at increasing distances from the target.

For each setting, we generate $R=1000$ independent samples at each sample size $n=250$, $500$, $1000$, $2000$, and $5000$, with $X\sim\mathrm{Unif}[-1,1]$. We construct pointwise $95\%$ COIN regions at $x\in\{-0.5,0,0.5\}$, using one working subsample of size $m=\lfloor5\sqrt n\rfloor$ drawn without replacement. The Fr\'echet estimator, regression weights, criterion centering, and variance estimate use the full sample. We use the one-sided construction with critical value $z_{0.95}\widehat V_n^{1/2}$, where $\widehat V_n$ is defined in Corollary~\ref{cor:COIN-var}.

\subsection{Global Fr\'echet regression for networks}\label{subsec:sim-networks}

Each response is the graph Laplacian of a weighted network with $20$ nodes divided into two communities of ten. We use a stochastic block model motivated by the network regression setting of \citet{mull:22:11}, with a shared random effect to induce dependence among edges. For network $i$, let $R_i\sim\mathrm{Unif}[-1,1]$ be independent of $X_i$. Conditional on $(X_i,R_i)$, edges are generated independently with probabilities
\[p_{i,jk}=\begin{cases}0.60+0.20X_i+0.12R_i,&j,k\text{ in the same community},\\0.25-0.10X_i+0.12R_i,&j,k\text{ in different communities}.\end{cases}\]
Each present edge receives an independent $\mathrm{Beta}(2,2)$ weight, and absent edges have weight zero. For the resulting adjacency matrix $A_i$, the response is $Y_i=\operatorname{diag}(A_i\bm 1)-A_i$, with distance $d_F(L_1,L_2)=\|L_1-L_2\|_F$.

The conditional mean edge weights are $0.30+0.10x$ within communities and $0.125-0.05x$ between communities. Their affine dependence on $x$ makes the corresponding Laplacian both the conditional Fr\'echet mean and the population global Fr\'echet regression target. Increasing $x$ strengthens connections within communities and weakens connections between them, producing a more pronounced community structure.

\subsection{Local Fr\'echet regression for univariate distributions}\label{subsec:sim-distributions}

The responses are Gaussian distributions $Y_i=N(\mu_i,\sigma_i^2)$, where
\[\mu_i=\sin(\pi X_i/2)+0.5(2U_i-1),\qquad \sigma_i=1+0.5\cos(\pi X_i/2)+0.5(2V_i-1),\]
and $U_i,V_i\sim\mathrm{Beta}(4,4)$ are mutually independent and independent of $X_i$. Under the Wasserstein metric, the conditional Fr\'echet mean has quantile function
\[Q_x(u)=\sin(\pi x/2)+\{1+0.5\cos(\pi x/2)\}\Phi^{-1}(u),\qquad 0<u<1,\]
where $\Phi$ is the standard normal distribution function. Both location and spread vary nonlinearly with $x$, while $U_i$ and $V_i$ introduce independent variation among distributions. %

We fit local linear Fr\'echet regression over nondecreasing quantile vectors, representing each response by $501$ equally spaced midpoint quantiles. Squared Wasserstein distances are approximated by the mean squared difference between these vectors. The regression uses the Epanechnikov kernel $K(u)=0.75(1-u^2)\mathbf{1}\{|u|\leq1\}$ and bandwidth $h=1.2n^{-1/5}$, with $Q_x$ as the target for coverage.

\subsection{Coverage and discrimination}\label{subsec:sim-results}

Table~\ref{tab:sim-coin} shows that COIN attains coverage close to the nominal level in both regression settings. The distributional regions are mildly conservative at $n=250$, with coverage between $0.966$ and $0.972$. At $n=5000$, coverage ranges from $0.943$ to $0.952$ for networks and from $0.948$ to $0.957$ for univariate distributions.

\begin{table}[tb]
\centering
\small
\caption{Empirical coverage of nominal $95\%$ COIN regions, based on $1000$ replications per sample size.}\label{tab:sim-coin}
\begin{minipage}{0.9\textwidth}
\renewcommand{\arraystretch}{1.15}
\setlength{\tabcolsep}{8pt}
\begin{tabular*}{\linewidth}{@{\extracolsep{\fill}}rccc@{\hspace{2em}}ccc@{}}
\toprule
& \multicolumn{3}{c}{Networks} & \multicolumn{3}{c}{Univariate distributions}\\
& \multicolumn{3}{c}{Global regression} & \multicolumn{3}{c}{Local regression}\\
\cmidrule(lr){2-4}\cmidrule(lr){5-7}
$n$ & $x=-0.5$ & $x=0$ & $x=0.5$ & $x=-0.5$ & $x=0$ & $x=0.5$\\
\midrule
250  & 0.951 & 0.966 & 0.960 & 0.972 & 0.972 & 0.966\\
500  & 0.958 & 0.959 & 0.963 & 0.950 & 0.948 & 0.959\\
1000 & 0.945 & 0.950 & 0.968 & 0.954 & 0.953 & 0.945\\
2000 & 0.961 & 0.962 & 0.951 & 0.946 & 0.965 & 0.947\\
5000 & 0.952 & 0.943 & 0.946 & 0.948 & 0.957 & 0.953\\
\bottomrule
\end{tabular*}
\par\smallskip
{\footnotesize Monte Carlo standard errors are approximately $0.007$ when coverage is $0.95$.\par}
\end{minipage}
\end{table}

\begin{figure}[!htbp]
\centering
\includegraphics[width=\textwidth]{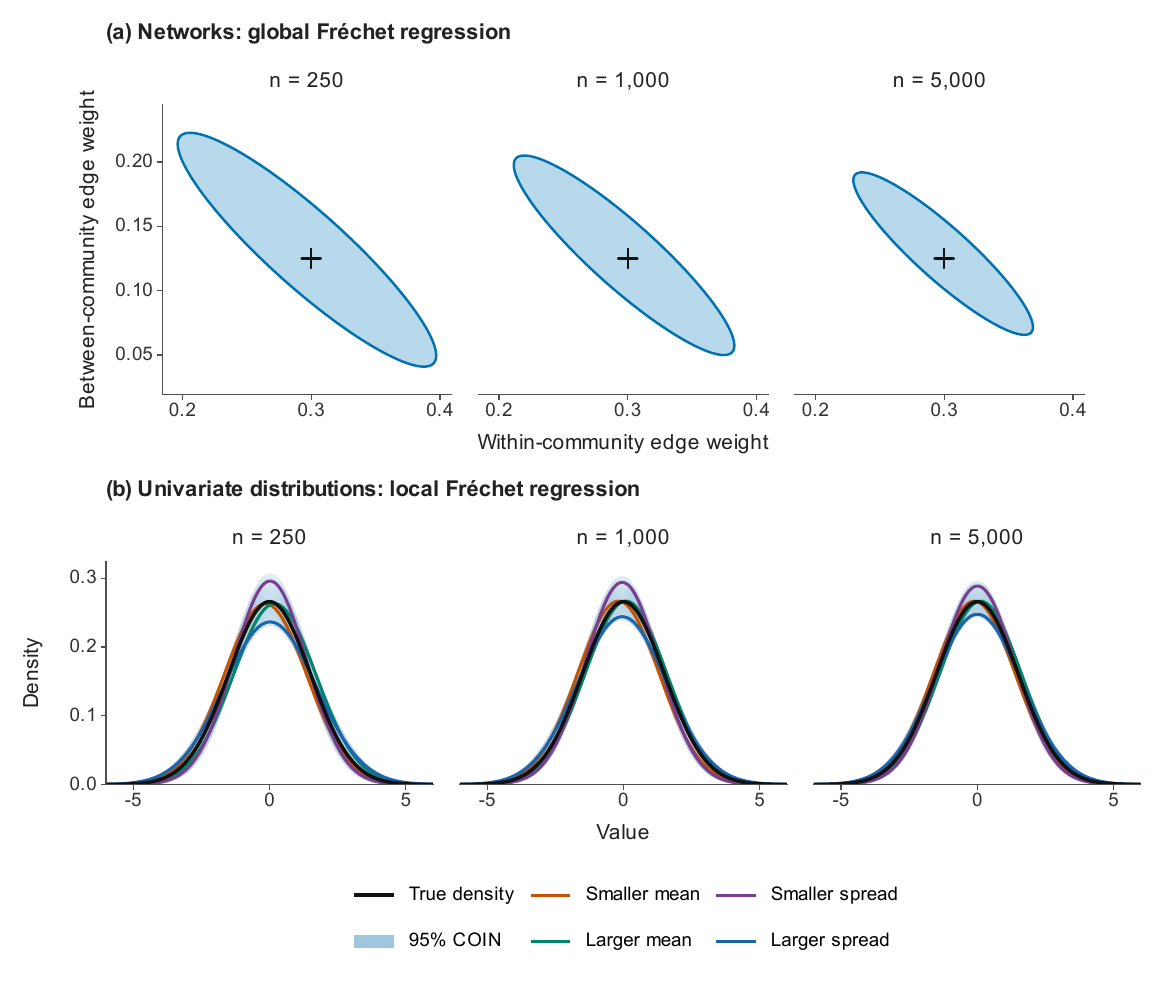}
\caption{Nominal $95\%$ COIN regions at $x=0$ for $n=250,1000,5000$ (columns). (a) Network regions obtained by varying the common edge weights within and between communities; crosses mark the true target. (b) Accepted Gaussian densities (pale blue) and the true density (black). The pale blue curves correspond to all accepted points on a $101\times101$ grid of means and standard deviations, supplemented by points along the region boundary. Four densities from the accepted grid are highlighted as solid curves: orange and green illustrate different locations, and purple and dark blue illustrate different spreads. Axes are common within each row. Each panel uses the replication whose displayed region area is closest to the median among $1000$ replications, assigning area zero to empty regions; distributional area is measured in the mean--standard deviation plane.}\label{fig:coin-regression-sections}
\end{figure}

Figure~\ref{fig:coin-regression-sections} illustrates the $95\%$ COIN regions at $x=0$ for both simulation settings. Since networks lie in a high-dimensional space, we visualize joint uncertainty in the common edge weights within and between communities. For univariate distributions, the pale blue curves are Gaussian densities contained in the COIN region, with both mean and standard deviation varying; the black curve is the true density. Four highlighted densities show how location and spread can vary within each region. In both settings, the displayed regions narrow as sample size increases, indicating greater precision about the target.

\begin{figure}[!htbp]
\centering
\includegraphics[width=\textwidth]{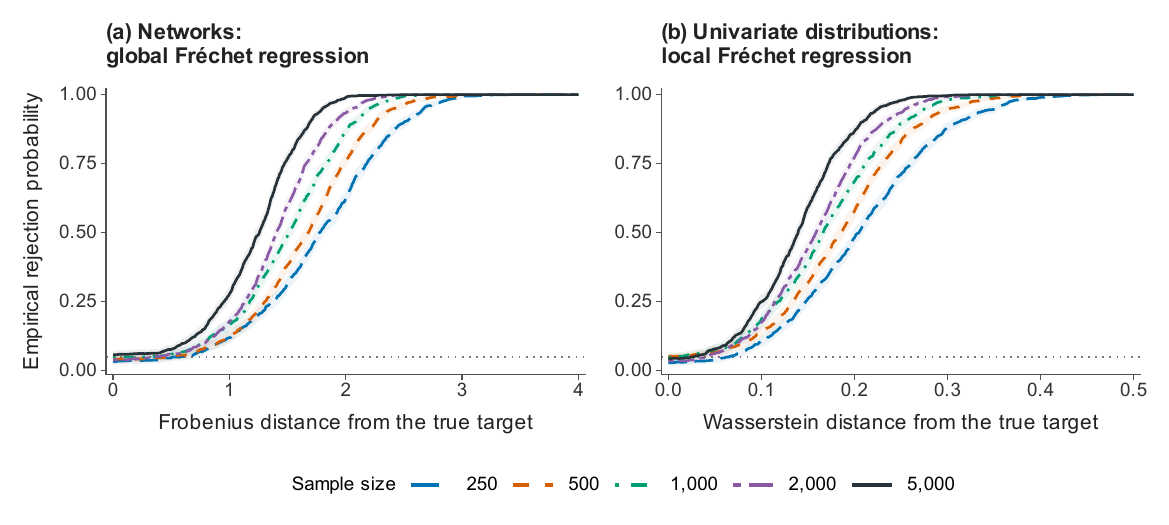}
\caption{Empirical rejection probabilities for alternatives to the regression target at $x=0$, plotted against Frobenius distance for networks (left) and Wasserstein distance for univariate distributions (right). Each curve uses $1000$ replications per sample size. Shading gives pointwise $95\%$ Monte Carlo intervals, and the dotted line marks the nominal level $0.05$.}\label{fig:coin-regression-rejection}
\end{figure}

Figure~\ref{fig:coin-regression-rejection} examines how effectively COIN excludes alternatives to the regression target at $x=0$. Network alternatives increase all edge weights within communities by the same amount, leaving weights between communities unchanged, over Frobenius distances $r\in[0,4]$ from the target. Distributional alternatives have quantile functions $Q_0(u)+r$, with Wasserstein distances $r\in[0,0.5]$. For each alternative, we report the proportion of the $1000$ samples in which it falls outside the COIN region. Rejection at the true target is close to $0.05$, whereas rejection of alternatives increases with distance. With larger samples one can detect  smaller departures: at Frobenius distance $2$, rejection rises from $0.625$ at $n=250$ to $0.865$ at $n=1000$ and $0.989$ at $n=5000$. The distributional curves show the same pattern. %

\section{Real data analysis}\label{sec:data}

\subsection{T cell markers: bivariate distributions across age}\label{subsec:data-cytometry}

Changes in T cell composition with age involve the balance between na\"ive and antigen-experienced cells. Joint expression of CD45RA and CCR7 helps characterize this balance: CCR7 is associated with homing to lymph nodes and distinguishes central from effector memory phenotypes \citep{sall:99}, while CD45RA occurs in both na\"ive CCR7-positive cells and differentiated CCR7-negative cells \citep{derh:11}. The joint distribution distinguishes these biologically different marker combinations and describes their relative abundance within a donor, beyond what is conveyed by average expression of each marker.
We analyze the flow cytometry data of \citet{gleh:26} that are publicly available for $205$ healthy donors aged $18$ to $68$ years from the two Regensburg cohorts. We use Navios measurements from the first visit of each donor. Each donor contributes one response: the bivariate distribution of CD45RA and CCR7 fluorescence among their gated CD3-positive T cells. These distributions are based on $3696$ to $50\,720$ cells per donor, with a median of $14\,997$. The sampling units %
are the $205$ donors.

Compensation for overlap between fluorescence channels and transformations such as arcsinh is established practice in flow cytometry \citep{coss:21,fina:10}. We use the processed data supplied by \citet{gleh:26}, who additionally apply CD3 relativisation (normalization) to align fluorescence across samples. For each channel, normalization uses a matched single-stain control to map the median fluorescence of CD3-negative cells to zero and that of CD3-positive cells to $10^4$. A subsequent arcsinh transformation compresses large values while preserving their sign. The resulting coordinates measure transformed fluorescence relative to the control reference: zero denotes the reference level and negative values  signals below it.

\begin{figure}[!htbp]
\centering
\includegraphics[width=\textwidth]{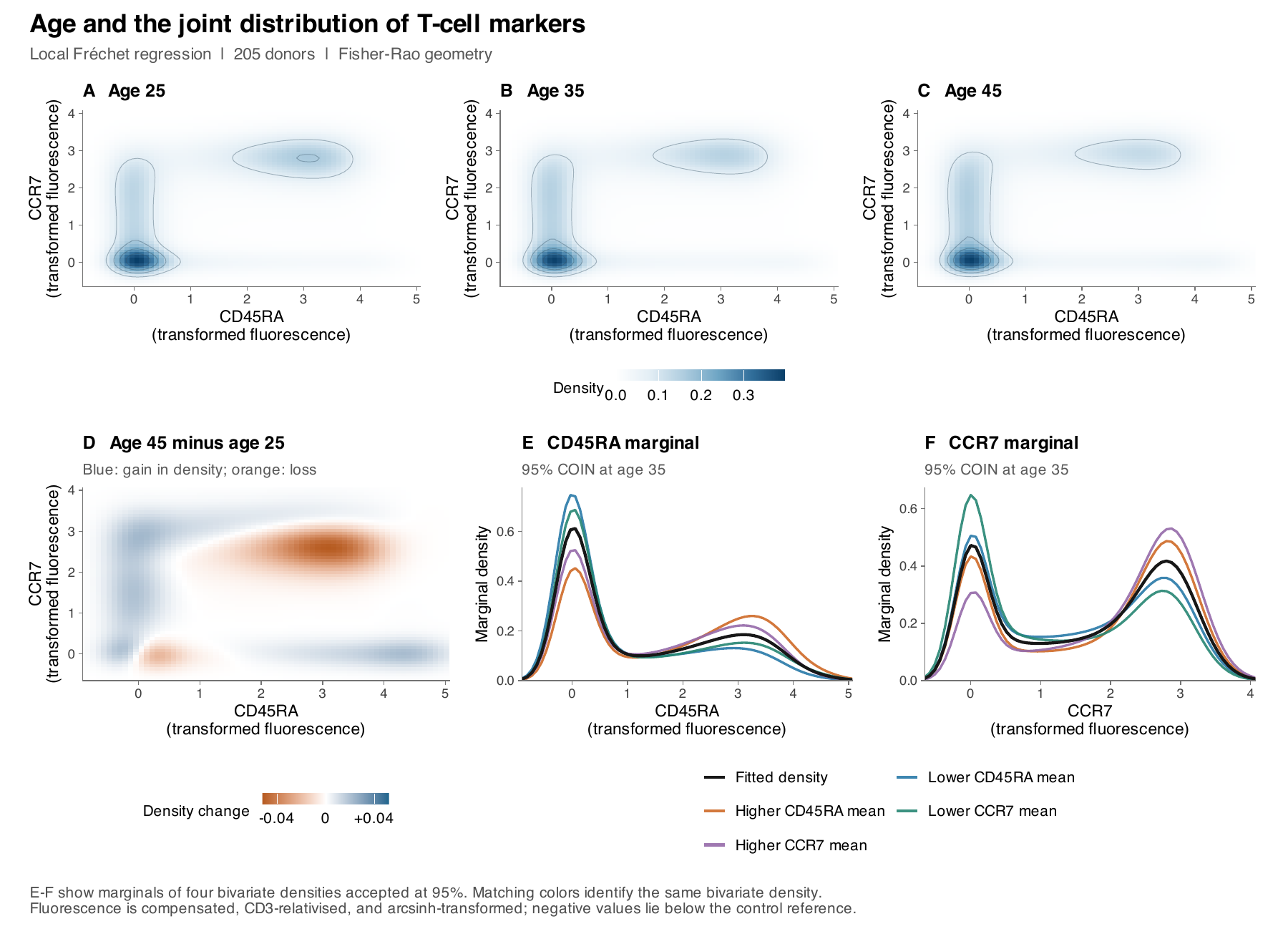}
\caption{Local Fr\'echet regression of the joint CD45RA--CCR7 fluorescence distribution on age for $205$ donors. Marker coordinates show fluorescence after compensation, CD3 relativisation, and an arcsinh transformation; negative values indicate signals below the control reference. A--C: fitted densities at ages $25$, $35$, and $45$, on a common density scale. D: fitted density at age $45$ minus that at age $25$; blue indicates an increase and orange a decrease. E--F: fitted marginal densities at age $35$ (black) and marginals of four bivariate densities in the $95\%$ COIN region (colors). The four densities vary the relative prominence of the modes through exponential tilting toward lower or higher marker means; matching colors identify the same bivariate density.}\label{fig:data-cytometry}
\end{figure}

The target is the conditional Fr\'echet mean of the bivariate distributions given age. We estimate each donor's density by kernel smoothing on a common $128\times128$ grid and fit local linear Fr\'echet regression under the Fisher--Rao metric of Example~\ref{exm:distributions}. Fivefold cross-validation selects the age bandwidth from $c\,n^{-1/5}$ years, $c\in\{20,30,\ldots,160\}$. The selected bandwidth, $h=110\,n^{-1/5}=37.9$ years, is used for both fitting and inference. We construct pointwise $95\%$ COIN regions at ages $25$, $35$, and $45$, using the one-sided construction with $m=\lfloor5\sqrt{205}\rfloor=71$ and the variance estimator in Corollary~\ref{cor:COIN-var}. The working subsample is drawn uniformly and independently of bandwidth selection. %
Figure~\ref{fig:data-cytometry} shows the fitted joint densities at ages $25$, $35$, and $45$. The two prominent modes are consistent with the mixture of T cell subsets: low fluorescence for both markers is characteristic of effector memory cells, whereas high fluorescence for both is characteristic of na\"ive cells \citep{sall:99,wert:14}.

Between ages $25$ and $45$, density decreases around the mode with higher fluorescence for both markers and increases elsewhere in the marker plane. Mean transformed CD45RA fluorescence under the fitted densities decreases from $1.358$ to $1.230$, and mean transformed CCR7 fluorescence from $1.648$ to $1.592$, with Fisher--Rao distance $0.124$ between the two densities. The difference surface locates these changes among distinct marker combinations, revealing variation in cell composition that the marker means alone do not describe. This contrast is stable when the density smoothing bandwidths are varied by $25\%$: the Fisher--Rao distance between ages $25$ and $45$ ranges from $0.121$ to $0.128$.
At age $35$, the $95\%$ COIN region contains bivariate densities with different balances between low and high marker fluorescence. The four examples in panels E--F have modes at similar locations but differ in their relative prominence, indicating uncertainty about the relative abundances. %

The reduced prominence of the mode with high CD45RA and CCR7 expression is consistent with a smaller relative contribution from na\"ive T cells at older ages. This pattern in the pooled CD3-positive population accords with the decline in na\"ive CD8 T cells reported by \citet{wert:14}. Cytomegalovirus (CMV) seropositivity is associated with a greater proportion of differentiated memory phenotypes \citep{derh:11,wert:14}; $70$ of the $205$ donors are CMV-seropositive, so the fitted age association describes a population with both infection histories.

\subsection{Uncertainty in a mean vertebrate gene tree}\label{subsec:data-trees}

The relationship of lungfish and coelacanth to tetrapods is central to understanding the evolutionary origin of land vertebrates. Analyses of $1290$ nuclear genes by \citet{lian:13} supported lungfish as the closest living relatives of tetrapods, while revealing substantial variation among individual gene trees. The BHV Fr\'echet mean summarizes these genealogies through both branching structure and branch length. A confidence region for this mean assesses which branches are supported after accounting for variation across genes.

We analyze the $1193$ gene trees retained by \citet{nye:17} after their exclusion of $97$ outlying trees. Each tree contains ten taxa: lungfish, coelacanth, three tetrapods (human, chicken, and frog), two ray-finned fishes (zebrafish and pufferfish), and three cartilaginous fishes (shark, skate, and chimaera). Following their analysis, we omit terminal branch lengths to focus on relationships among groups of taxa. Taking genes as sampling units and assuming independence across genes, the target is the population Fr\'echet mean of the gene trees under the BHV metric on unrooted trees with internal branch lengths \citep{bill:01}. We compute the sample mean by geodesic averaging and branch length optimization \citep{mill:15}, and construct a one-sided $95\%$ COIN region with $m=\lfloor5\sqrt{1193}\rfloor=172$ and the variance estimator in Corollary~\ref{cor:COIN-var}.

\begin{figure}[!htbp]
\centering
\includegraphics[width=\textwidth]{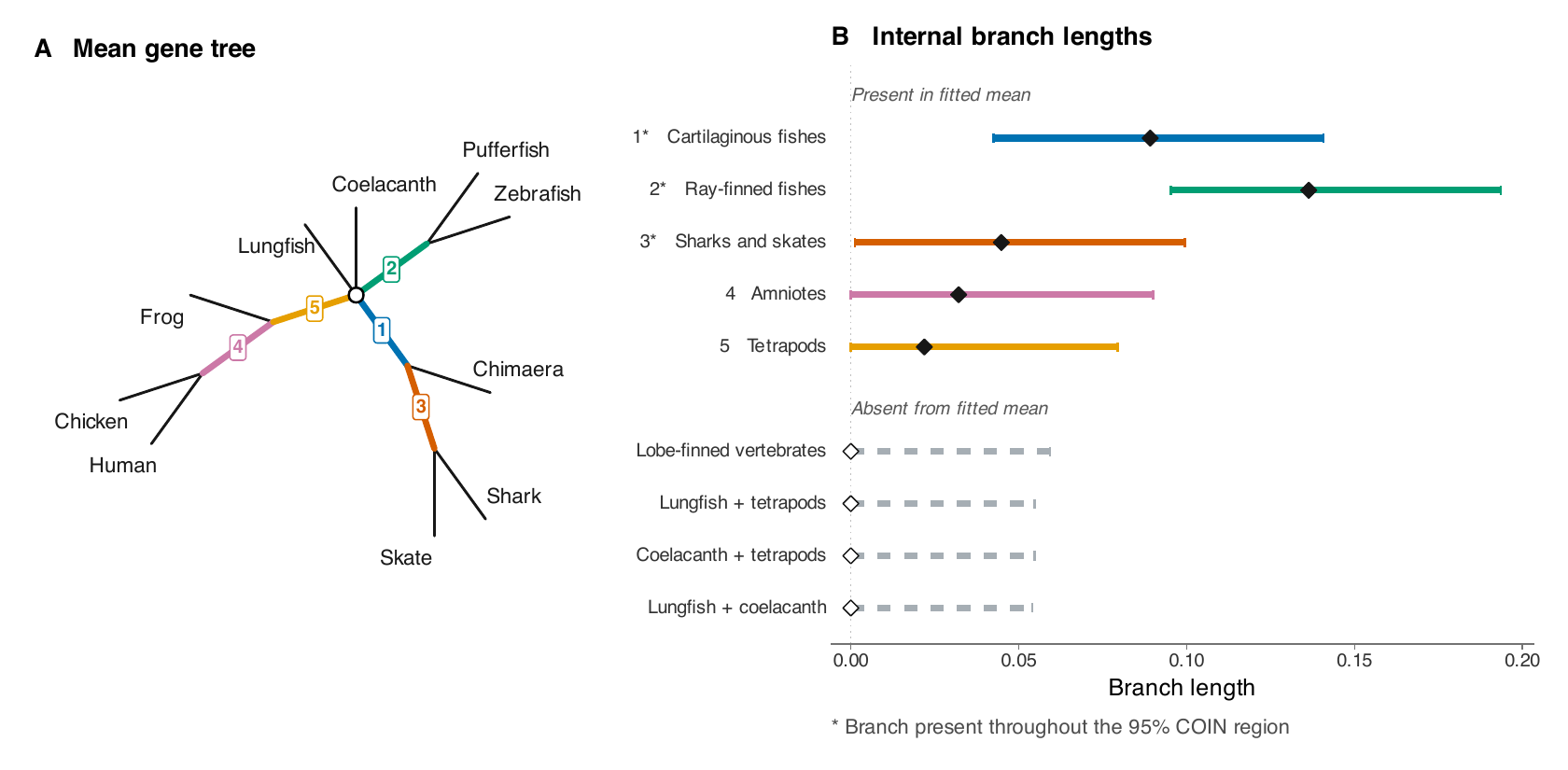}
\caption{BHV Fr\'echet mean and $95\%$ COIN inference for $1193$ vertebrate gene trees. A: schematic of the fitted unrooted tree. Thin black branches lead to individual taxa; their lengths are omitted from the analysis. The open circle marks the unresolved junction. B: outer bounds enclosing internal branch lengths over the joint COIN region. Matching colors and numbers identify the five internal branches of the fitted mean. Dashed gray bounds describe additional internal splits absent from the fitted mean but represented in the region. Diamonds mark fitted lengths, with open diamonds at zero denoting absent splits. Each row names one taxon group separated by the split. Asterisks mark the three branches with positive lower bounds, establishing their presence throughout the region.}\label{fig:data-trees}
\end{figure}

Figure~\ref{fig:data-trees} shows the fitted mean tree in Panel A and bounds on internal branch lengths over the $95\%$ COIN region in Panel B. Each internal branch separates the taxa into two groups, called a split. For example, the amniote branch separates human and chicken from the remaining taxa, while the tetrapod branch also includes frog. Matching colors and numbers link the five internal branches of the fitted mean to their bounds. The thin black terminal branches in Panel A connect individual taxa to the tree and have no corresponding rows in Panel B. The gray dashed bounds in Panel B concern additional internal splits with zero fitted lengths. These splits are absent from the fitted mean but can occur in other trees within the COIN region. A positive lower bound establishes that the corresponding split is present throughout the region.

The fitted mean has five positive internal branches, compared with seven in a fully resolved tree on ten taxa. At the junction marked by the open circle, two branches have collapsed to zero, leaving the relationships among lungfish, coelacanth, and tetrapods unresolved, consistent with the mean reported by \citet{nye:17}. The confidence construction of \citet{will:19} assumes a fully resolved population mean and cannot be applied directly to this unresolved sample mean. Although \citet{lamm:24} accommodate unresolved means, their tests assess the presence of specified splits rather than quantify uncertainty in branch lengths. COIN provides a joint region for topology and branch lengths through the squared-distance criterion, allowing the mean to be unresolved.

The region provides clear support for the cartilaginous and ray-finned fish groupings. Branches $1$ and $2$, which separate these groups from the remaining taxa, are present in every tree in the region. Their fitted lengths are $0.0892$ and $0.1364$, respectively, and their lengths throughout the region are bounded by $[0.0425,0.1408]$ and $[0.0954,0.1936]$. The region also requires branch $3$, which groups shark and skate, with lengths bounded by $[0.0012,0.0995]$. These bounds account for all tree topologies, as described in Appendix~\ref{app:data-trees}.

The relationship among lungfish, coelacanth, and tetrapods is less precisely determined. For example, the fitted mean has no internal branch grouping lungfish with coelacanth, but the COIN region contains fully resolved trees with this grouping. It also contains fully resolved trees grouping lungfish with tetrapods or coelacanth with tetrapods. These three alternatives correspond to the last three rows of Panel B in Figure~\ref{fig:data-trees}. Figure~\ref{fig:data-tree-resolutions} in Appendix~\ref{app:data-trees} shows accepted combinations of the two additional branch lengths for each alternative, with the other branches fixed at their fitted lengths. Thus support for the cartilaginous and ray-finned fish groupings coexists with uncertainty about the placement of the lobe-finned lineages. This uncertainty concerns the mean gene tree, complementing the species tree analyses of \citet{lian:13}.

\section{Discussion}

The working subsample size is a natural focus for further methodological development. Increasing it reduces the sampling variability of the criterion average, but makes errors from estimating the target and nuisance parameters more consequential for calibration. Selecting this size using estimates of the relevant errors could improve precision while preserving coverage.
Extensions to additive regression \citep{choi:26}, regression fitted by neural networks \citep{zhou2026end,kim:25,cui:26}, and local regression with Riemannian predictors \citep{im:26} are also of interest. For each setting, the main task is to identify the relevant population criterion and establish bounds on the errors introduced by estimating its minimizer and any nuisance quantities, together with a suitable limit theorem for the criterion fluctuations. These conditions provide a route from estimation guarantees to inference for a wider class of object regression models.

\appendix

\section{Proofs for Section \ref{sec:gen}}\label{app:gen}

\subsection{Proof of Proposition \ref{prp:pre}} \quad 

For each fixed $\omega$, the independent centered summands $X_{m,i}=(r_m/m)\tilde q(\omega,W_i;\eta_0)$ satisfy the three conditions of Theorem~2.1 in \citet{pauly:11} by Assumption~\ref{ass:0}. Its unconditional central limit theorem therefore yields  $\check T_m(\omega)\leadsto N(0,V(\omega))$. The identity
\[\tilde T_m(\omega)=\check T_m(\omega)+r_m\{Q(\omega;\eta_0)-Q(\omega_0;\eta_0)\}\]
then proves the signed normal limit at $\omega=\omega_0$. For each fixed $\omega\neq\omega_0$, Assumption~\ref{ass:1} makes the criterion gap strictly positive. Since $r_m\to\infty$ and $\check T_m(\omega)=O_{\Prob}(1)$, $\tilde T_m(\omega)\stackrel{\Prob}{\to}+\infty$.

\subsection{Proof of Proposition \ref{prp:test-stat-lim}} \quad

We only prove (i) since the proof of (ii) is almost the same. Observe that
\begin{align*}
&T_{m,n}(\omega) - \tilde{T}_m(\omega)\\
&= {r_m \over m}\sum_{i=1}^m \{q(\omega, W_i;\hat{\eta}) - Q_n(\hat{\omega};\hat{\eta})\} - {r_m \over m}\sum_{i=1}^m \{q(\omega,W_i;\eta_0) - Q(\omega_0;\eta_0)\}\\
&= {r_m \over m}\sum_{i=1}^m \{q(\omega, W_i;\hat{\eta}) - q(\omega, W_i;\eta_0)\} - r_m\{Q_n(\hat{\omega};\hat{\eta}) -  Q(\omega_0;\eta_0)\}\\
&= o_{\Prob}(1) - r_m\{Q_n(\hat{\omega};\hat{\eta}) -  Q(\omega_0;\eta_0)\}. 
\end{align*}
Further, 
\begin{align}\label{eq:COIN-boot-Q}
&r_m\{Q_n(\hat{\omega};\hat{\eta}) - Q(\omega_0;\eta_0)\} \nonumber \\
&= r_m\{Q_n(\hat{\omega};\hat{\eta}) - Q_n(\omega_0;\eta_0)\} + r_m\{Q_n(\omega_0;\eta_0) - Q(\omega_0;\eta_0)\} \nonumber \\
&= {r_m \over n}\sum_{i=1}^n\{q(\hat{\omega},W_i;\hat{\eta}) - q(\omega_0,W_i;\eta_0)\} + {r_m \over n}\sum_{i=1}^n\tilde{q}(\omega_0,W_i;\eta_0) = o_{\Prob}(1) + o_{\Prob}(1).
\end{align}
Therefore, Proposition \ref{prp:pre} yields the desired result.

\subsection{Proof of Corollary \ref{cor:COIN-var}}\quad 

Write $q_i^0=q(\omega_0,W_i;\eta_0)$ and $\hat q_i=q(\hat\omega,W_i;\hat\eta)$. Let $\boldsymbol q^0=(q_1^0,\ldots,q_n^0)^\top$, $\hat{\boldsymbol q}=(\hat q_1,\ldots,\hat q_n)^\top$, and $P_n=I_n-n^{-1}\boldsymbol 1_n\boldsymbol 1_n^\top$. Define $V_n^0=r_m^2\|P_n\boldsymbol q^0\|^2/(nm)$. The reverse triangle inequality and $\|P_n v\|\leq\|v\|$ imply
\[\left|\hat V_n^{1/2}-(V_n^0)^{1/2}\right|\leq\frac{r_m}{\sqrt{nm}}\|P_n(\hat{\boldsymbol q}-\boldsymbol q^0)\|\leq\left\{\frac{r_m^2}{nm}\sum_{i=1}^n(\hat q_i-q_i^0)^2\right\}^{1/2}=o_{\Prob}(1).\]
Assumption \ref{ass:COIN-var}(i) yields $V_n^0\stackrel{\Prob}{\to}V(\omega_0)$ and hence $\hat V_n\stackrel{\Prob}{\to}V(\omega_0)$. 

\subsection{Proof of Theorem \ref{thm:COIN-var}} \quad 

Proposition \ref{prp:test-stat-lim} and Slutsky's theorem imply
\[\frac{T_{m,n}(\omega_0)}{\hat V_n^{1/2}}\leadsto N(0,1),\]
which establishes the coverage assertion.

\subsection{Proof of Proposition \ref{prp:CR-boot}}  \quad

\noindent
We prove Proposition \ref{prp:CR-boot} in several steps. 

\vspace{7pt}
\noindent
{\bf (Step 1)} 

Define $\tilde{T}_m^{*}(\omega_0) = {r_m \over m}\sum_{i=1}^m \xi_i\tilde{q}(\omega_0,W_i;\eta_0)$. In this step, we will show 
\begin{align}\label{lim:COIN-boot1}
\sup_{t \in \mathbb{R}}\left|\Prob(\tilde{T}_m^{*}(\omega_0)\leq t|\{W_i\}_{i=1}^n) - \Prob(Z_0\leq t)\right| \stackrel{\Prob}{\to} 0\quad \text{as $n \to \infty$},
\end{align}
where $Z_0 \sim N(0,V(\omega_0))$. Note that as $n \to \infty$, ${r_m \over m}\max_{1 \leq i \leq m}|\tilde{q}(\omega_0,W_i;\eta_0)|\stackrel{\Prob}{\to} 0$ and
\begin{align*}
\Var(\tilde{T}_m^{*}(\omega_0)|\{W_i\}_{i=1}^n) &= {r_m^2 \over m^2}\sum_{i=1}^m\tilde{q}(\omega_0,W_i;\eta_0)^2 \stackrel{\Prob}{\to} V(\omega_0).
\end{align*}
Then, from Theorem 4.1 in \cite{pauly:11}, we have $d_1(\mathcal{L}(\tilde{T}_m^{*}(\omega_0)|\{W_i\}_{i=1}^n), \mathcal{L}(Z_0)) \stackrel{\Prob}{\to} 0$ as $n \to \infty$, where $\mathcal{L}(Z)$ and $\mathcal{L}(Z|\{W_i\}_{i=1}^n)$ denote the law of a random variable $Z$ and the conditional law of $Z$ given $\{W_i\}_{i=1}^n$, respectively, and $d_1$ denotes a distance that metrizes weak convergence on $\mathbb{R}$, e.g. the Prohorov metric (see p.394 in \cite{dudl:02}). This, together with the continuity of the distribution of $Z_0$, implies (\ref{lim:COIN-boot1}).

\vspace{7pt}
\noindent
{\bf (Step 2)} 

In this step, we will show that for any $\varepsilon>0$, 
\begin{align}\label{lim:COIN-boot2}
\Prob\left(\left.|T_{m,n}^*(\hat{\omega}) - \tilde{T}_m^*(\omega_0)|>\varepsilon \right|\{W_i\}_{i=1}^n\right) \stackrel{\Prob}{\to} 0\quad \text{as $n \to \infty$}.
\end{align}

Observe that
\begin{align}\label{eq:COIN-boot-AN}
&T_{m,n}^{*}(\hat{\omega}) - \tilde{T}_m^{*}(\omega_0) \nonumber \\
&= {r_m \over m}\sum_{i=1}^m \xi_i\left\{q(\hat{\omega},W_i;\hat{\eta}) - q(\omega_0, W_i;\eta_0)\right\} - \left({1 \over m}\sum_{i=1}^m \xi_i\right)r_m \{Q_n(\hat{\omega};\hat{\eta}) - Q(\omega_0;\eta_0)\} \nonumber\\
&= {r_m \over m}\sum_{i=1}^m \xi_i\left\{q(\hat{\omega},W_i;\hat{\eta}) - q(\omega_0, W_i;\eta_0)\right\} + O_{\Prob}(m^{-1/2}) \times o_{\Prob}(1) \nonumber\\
&=  {r_m \over m}\sum_{i=1}^m \xi_i\left\{q(\hat{\omega},W_i;\hat{\eta}) - q(\omega_0, W_i;\eta_0)\right\} + o_{\Prob}(1) =:A + o_{\Prob}(1),
\end{align}
where the second equality follows from (\ref{eq:COIN-boot-Q}). For $A$, we have
\begin{align*}
\Var(A|\{W_i\}_{i=1}^n)
&= {r_m^2 \over m^2}\sum_{i=1}^m(q(\hat{\omega},W_i;\hat{\eta}) - q(\omega_0, W_i;\eta_0))^2 = o_{\Prob}(1).
\end{align*}
Combining this and (\ref{eq:COIN-boot-AN}) yields (\ref{lim:COIN-boot2}). Note that (\ref{lim:COIN-boot2}) implies that there exists a sequence $\delta_n \to 0$ as $n \to \infty$ such that
\begin{align}\label{lim:COIN-AN}
\Prob\left(\left.|T_{m,n}^{*}(\hat{\omega}) - \tilde{T}_m^{*}(\omega_0)|>\delta_n \right|\{W_i\}_{i=1}^n\right) \stackrel{\Prob}{\to} 0\quad \text{as $n \to \infty$}.
\end{align}

\vspace{7pt}
\noindent
{\bf (Step 3)} 

In this step, we establish the desired conclusion. To this end, we will show
\begin{align}\label{lim:COIN-boot3}
\sup_{t \in \mathbb{R}}\left|\Prob(T_{m,n}^*(\hat{\omega})\leq t|\{W_i\}_{i=1}^n) - \Prob(Z_0\leq t)\right| \stackrel{\Prob}{\to} 0\quad \text{as $n \to \infty$}.
\end{align}
Applying (\ref{lim:COIN-boot1}) and (\ref{lim:COIN-AN}), we have
\begin{align*}
\Prob(T_{m,n}^{*}(\hat{\omega})\leq t|\{W_i\}_{i=1}^n) 
&\leq \Prob(\tilde{T}_m^{*}(\omega_0)\leq t + \delta_n|\{W_i\}_{i=1}^n) + o_{\Prob}(1)\\
&= \Prob(Z_0 \leq t + \delta_n) + o_{\Prob}(1)\\
&= \Prob(Z_0 \leq t) + o_{\Prob}(1)
\end{align*}
uniformly in $t \in \mathbb{R}$ where the last equality follows from the anti-concentration inequality (see Theorem 3 in \cite{CCK:15}). Likewise, we have $\Prob(T_{m,n}^{*}(\hat{\omega})\leq t|\{W_i\}_{i=1}^n) \geq \Prob(Z_0 \leq t ) - o_{\Prob}(1)$ uniformly in $t \in \mathbb{R}$ and hence we obtain (\ref{lim:COIN-boot3}). Therefore, Proposition \ref{prp:pre} and (\ref{lim:COIN-boot3}) yield the desired result.

\subsection{Proof of Theorem \ref{thm:CR-boot}}\quad
 
 Note that $\omega_0 \in \mathcal{C}^*_{1-\alpha}$ if and only if $T_{m,n}(\omega_0) \leq \hat{c}_{1-\alpha}$. From Proposition \ref{prp:test-stat-lim}, we have $T_{m,n}(\omega_0) - \tilde{T}_m(\omega_0) = o_{\Prob}(1)$. This and Proposition \ref{prp:pre} yield that there exists a sequence of constants $\delta_{n,1} \to 0$ as $n \to \infty$ such that
\[
\sup_{t \in \mathbb{R}}|\Prob(T_{m,n}(\omega_0)\leq t) - \Prob(Z_0\leq t)| \leq \delta_{n,1}.
\]
Moreover, (\ref{lim:COIN-boot3}) yields that there exists a sequence of constants $\delta_{n,2} \to 0$ such that with probability greater than $1-\delta_{n,2}$, 
\[
\sup_{t \in \mathbb{R}}|\Prob(T_{m,n}^{*}(\hat{\omega})\leq t|\{W_i\}_{i=1}^n) - \Prob(Z_0\leq t)| \leq \delta_{n,2}.
\]
Let $\mathcal{E}_n$ denote the event on which these inequalities hold and let $c_{1-\alpha}$ denote the $(1-\alpha)$-th quantile of $Z_0$. Note that $\lim_{n \to \infty}\Prob(\mathcal{E}_n)=1$. Define $\delta'_n = \max\{\delta_{n,1}, \delta_{n,2}\}$. Then on $\mathcal{E}_n$, we have
\[
\Prob(T_{m,n}^{*}(\hat{\omega})\leq c_{1-\alpha + \delta'_n}|\{W_i\}_{i=1}^n) \geq \Prob(Z_0\leq c_{1-\alpha + \delta'_n})-\delta'_n = 1-\alpha. 
\]
This yields on $\mathcal{E}_n$, $\hat{c}_{1-\alpha} \leq c_{1-\alpha+\delta'_n}$. Likewise, one can see $c_{1-\alpha-\delta'_n} \leq \hat{c}_{1-\alpha}$ on $\mathcal{E}_n$. Then we have
\begin{align*}
\Prob(T_{m,n}(\omega_0)\leq \hat{c}_{1-\alpha})
&\leq \Prob(T_{m,n}(\omega_0)\leq c_{1-\alpha+\delta'_n}) + \Prob(\mathcal{E}_n^c)\\
&=\Prob(Z_0\leq c_{1-\alpha + \delta'_n}) + o(1)\\
&= 1-\alpha + \delta'_n + o(1) = 1-\alpha + o(1). 
\end{align*}
Likewise,
\begin{align*}
\Prob(T_{m,n}(\omega_0)\leq \hat{c}_{1-\alpha})
&\geq \Prob(T_{m,n}(\omega_0)\leq c_{1-\alpha-\delta'_n}) - \Prob(\mathcal{E}_n^c)\\
&= 1-\alpha-\delta'_n+o(1)=1-\alpha+o(1).
\end{align*}
Therefore, we obtain the desired result.

\section{Proofs for Section \ref{sec:app}}\label{app:app}

In each proof, choose a fixed bounded set $\mathcal B$ containing the response support $\mathcal M_0$, the population targets under consideration, and a fixed-radius neighborhood of these targets. For uniform global regression, the image $\{m_\oplus(x):x\in\mathcal I\}$ is bounded by compactness of $\mathcal I$ and H\"older continuity. The assumed pointwise or uniform convergence rates ensure that the corresponding estimators belong to $\mathcal B$ with probability tending to one. Any fixed candidate can be included by enlarging $\mathcal B$. Write $D_{\mathcal B}=\sup_{\mu,\nu\in\mathcal B}d(\mu,\nu)<\infty$. Bounds involving estimated objects are applied on this event; its complement has probability tending to zero.

\subsection{Proofs for Section \ref{subsec:F-mean}}\label{app:F-mean}

\subsubsection{Proof of Proposition \ref{prp:FM-inf}} \quad 

Note that $\tilde{q}(\omega, W_i;\eta_0) = d^p(\omega,W_i) - \E[d^p(\omega,W_1)]$, $p \in \{1,2\}$. Observe that for $\omega_1,\omega_2 \in \mathcal B$,
\begin{align*}
|d^p(\omega_1,W_i) - d^p(\omega_2,W_i)| &\leq \max\{1,2D_{\mathcal B}\}d(\omega_1,\omega_2).
\end{align*}

To prove Proposition \ref{prp:FM-inf}, it suffices to verify Assumptions \ref{ass:0}, \ref{ass:2}, \ref{ass:COIN-var}, and \ref{ass:3}. We only prove the case $p=2$ since the result for $p=1$ follows by a similar argument. 

\vspace{7pt}
\noindent
{\bf Verification of Assumption \ref{ass:0}}

\vspace{7pt}
\noindent
{\bf (Condition (i))}
\begin{align*}
&{1 \over \sqrt{m}}\max_{1 \leq i \leq m}|d^2(\omega, W_i) - \E[d^2(\omega,W_1)]| \\
&\leq {1 \over \sqrt{m}}\left\{\max_{1 \leq i \leq m}d^2(\omega, W_i) + \E[d^2(\omega, W_1)]\right\}
\lesssim {1 \over \sqrt{m}}.
\end{align*}

\vspace{7pt}
\noindent
{\bf (Condition (ii))}
\begin{align*}
&{1 \over m}\sum_{i=1}^m\{d^2(\omega, W_i) - \E[d^2(\omega,W_1)]\}^2\\
&= {1 \over m}\sum_{i=1}^m d^4(\omega, W_i) -2\E[d^2(\omega, W_1)]{1 \over m}\sum_{i=1}^m d^2(\omega, W_i) + \E[d^2(\omega,W_1)]^2\\
&= \E[d^4(\omega,W_1)] - \E[d^2(\omega,W_1)]^2 + o_{\Prob}(1) \stackrel{\Prob}{\to} \Var(d^2(\omega, W_1)) =: V(\omega). 
\end{align*}

\vspace{7pt}
\noindent
{\bf (Condition (iii))}
\begin{align*}
&{1 \over m}\E\left[\max_{1 \leq i \leq m}|d^2(\omega, W_i) - \E[d^2(\omega,W_1)]| ^2\right]\\
&\leq {2 \over m}\left\{\E\left[\max_{1 \leq i \leq m}d^4(\omega, W_i)\right] + \E[d^2(\omega,W_1)]^2\right\}
\lesssim {1 \over m}. 
\end{align*}

\vspace{7pt}
\noindent
{\bf Verification of Assumption \ref{ass:2}}  

\vspace{7pt}
\noindent
{\bf (Condition (i))}

Since $q(\omega, W_i;\eta) = d^2(\omega,W_i)$, Condition (i) holds. 

\vspace{7pt}
\noindent
{\bf (Condition (ii))}
\begin{align*}
{\sqrt{m} \over n}\sum_{i=1}^n \left|d^2(\hat m_{\oplus,2},W_i) - d^2(m_{\oplus,2},W_i)\right| &\lesssim \sqrt{m}d(\hat m_{\oplus,2},m_{\oplus,2})\\
&= O_{\Prob}\left(\sqrt{{m \over n^{1 \over (\beta-1)}}}\right) = o_{\Prob}(1).
\end{align*}

\vspace{7pt}
\noindent
{\bf (Condition (iii))}
\begin{align*}
 {\sqrt{m} \over n}\sum_{i=1}^n \{d^2(m_{\oplus,2},W_i) - \E[d^2(m_{\oplus,2},W_1)]\} = O_{\Prob}(\sqrt{m/n}) = o_{\Prob}(1). 
\end{align*}

\vspace{7pt}
\noindent
{\bf Verification of Assumption \ref{ass:COIN-var}}
\quad  

\vspace{7pt}
\noindent
{\bf (Condition (i))}

This follows from 
\begin{align*}
&{1 \over n}\sum_{i=1}^n \{d^2(\omega, W_i) - \E[d^2(\omega,W_1)]\}^2\stackrel{\mathrm{P}}{\to} \Var(d^2(\omega,W_1)),\\
&{1 \over n}\sum_{i=1}^n d^2(\omega,W_i) \stackrel{\mathrm{P}}{\to} \E[d^2(\omega,W_1)].
\end{align*}

\vspace{7pt}
\noindent
{\bf (Condition (ii))}

Since 
\[
{r_m^2 \over nm}\sum_{i=1}^n \{q(\hat{\omega},W_i;\hat{\eta}) - q(\omega_0,W_i;\eta_0)\}^2 \leq {r_m^2 \over m}\max_{1 \leq i \leq n}|q(\hat{\omega},W_i;\hat{\eta}) - q(\omega_0,W_i;\eta_0)|^2, 
\]
it suffices to show that ${r_m \over \sqrt{m}}\max_{1 \leq i \leq n}|q(\hat{\omega},W_i;\hat{\eta}) - q(\omega_0,W_i;\eta_0)|=o_{\Prob}(1)$. We can verify this since
\begin{align*}
\max_{1 \leq i \leq n}|d^2(\hat m_{\oplus,2}, W_i)-d^2(m_{\oplus,2}, W_i)| 
&\lesssim d(\hat m_{\oplus,2},m_{\oplus,2}) = o_{\Prob}(1). 
\end{align*}

\vspace{7pt}
\noindent
{\bf Verification of Assumption \ref{ass:3}}\quad  

We can verify Assumption \ref{ass:3} by applying an argument analogous to that used for Assumption \ref{ass:COIN-var}(ii). 

\subsubsection{Proof of Proposition \ref{prp:TST}}\quad 

For $p\in\{1,2\}$, the full-sample centering term cancels exactly, giving
\[T_{m,n}(\hat m'_{\oplus,p})-T_{m,n}(m'_{\oplus,p})=\frac1{\sqrt m}\sum_{i=1}^m\{d^p(\hat m'_{\oplus,p},W_i)-d^p(m'_{\oplus,p},W_i)\}.\]
The distance bound above and $n_1\asymp n$ imply
\[|T_{m,n}(\hat m'_{\oplus,p})-T_{m,n}(m'_{\oplus,p})|\leq\max\{1,2D_{\mathcal B}\}\sqrt m\,d(\hat m'_{\oplus,p},m'_{\oplus,p})=o_{\Prob}(1).\]
Under $\mathbb H_0$, Proposition~\ref{prp:test-stat-lim} and variance consistency give $T_{m,n}(\hat m'_{\oplus,p})/\hat V_n^{1/2}\leadsto N(0,1)$. Under $\mathbb H_1$, the same proposition gives positive divergence at the fixed candidate $m'_{\oplus,p}$, and the displayed bound transfers it to $\hat m'_{\oplus,p}$. These statements yield the level and power assertions for the one-sided test.

\subsection{Proofs for Section \ref{subsec:GFR}}\label{app:GFR}

\subsubsection{Proof of Proposition \ref{prp:GFR:inf}}\quad

Note that 
\[
\tilde{q}(\omega, W_i;\eta) = w(x,X_i;\eta)d^2(\omega,Y_i) - \E[w(x,X_i;\eta)d^2(\omega,Y_i)].
\]
Observe that
\begin{align*}
&|w(x, X_i;\eta)d^2(\omega_1,Y_i) - w(x, X_i;\eta)d^2(\omega_2,Y_i)|\\
&\leq 2D_{\mathcal B}\sup_{x,z \in \mathcal{X},\eta \in \Gamma}|w(x,z;\eta)|d(\omega_1,\omega_2)\\
&\leq 2D_{\mathcal B}\sup_{x,z \in \mathcal{X},\eta \in \Gamma}\left(1 + {\|x-\mu\|\|z-\mu\| \over \lambda_{\min}(\Sigma)}\right)d(\omega_1,\omega_2)
\end{align*}
for $\omega_1,\omega_2 \in \mathcal B$ and
\begin{align*}
&|w(x, X_i;\eta_1)d^2(\omega,Y_i) - w(x, X_i;\eta_2)d^2(\omega,Y_i)| \\
&\lesssim D_{\mathcal B}^2\{\|\Sigma_1-\Sigma_2\|_F+\|\mu_1-\mu_2\|\},
\end{align*}
where $\lambda_\mathrm{min}(\Sigma)$ denotes the minimum eigenvalue of the matrix $\Sigma$. The last bound holds for $\omega\in\mathcal B$ and $\eta_1,\eta_2$ in a fixed compact neighborhood of $\eta_0$ with covariance eigenvalues bounded away from zero; its constant depends only on that neighborhood and $\mathcal X$. The bounds involving $\hat\eta$ are applied on the event that it belongs to this neighborhood. We also note that $\|\hat{\mu} - \mu_0\| = O_{\Prob}(n^{-1/2})$, $\|\hat{\Sigma} - \Sigma_0\|_F = O_{\Prob}(n^{-1/2})$.

\vspace{7pt}
Now we verify Assumptions \ref{ass:0}, \ref{ass:2}, \ref{ass:COIN-var}, and \ref{ass:3}. 

\noindent
{\bf Verification of Assumption \ref{ass:0}}

\vspace{7pt}
\noindent
{\bf (Condition (i))}
\begin{align*}
&{1 \over \sqrt{m}}\max_{1 \leq i \leq m}\left|w(x,X_i;\eta_0)d^2(\omega,Y_i) - \E[w(x,X_i;\eta_0)d^2(\omega,Y_i)]\right|\\
&\leq {1 \over \sqrt{m}}\left\{\max_{1 \leq i \leq m}\left|w(x,X_i;\eta_0)d^2(\omega,Y_i)\right| + \left|\E[w(x,X_i;\eta_0)d^2(\omega,Y_i)]\right|\right\}\lesssim {1 \over \sqrt{m}}. 
\end{align*}

\vspace{7pt}
\noindent
{\bf (Condition (ii))}
\begin{align*}
&{1 \over m}\sum_{i=1}^m \left\{w(x,X_i;\eta_0)d^2(\omega,Y_i) - \E[w(x,X_i;\eta_0)d^2(\omega,Y_i)]\right\}^2\\
& = {1 \over m}\sum_{i=1}^m w(x,X_i;\eta_0)^2d^4(\omega,Y_i) -{2 \over m}\sum_{i=1}^m w(x,X_i;\eta_0)d^2(\omega,Y_i)\E[w(x,X_i;\eta_0)d^2(\omega,Y_i)]\\ 
&\quad + \E[w(x,X_i;\eta_0)d^2(\omega,Y_i)]^2\\
&= \E\left[w(x,X_i;\eta_0)^2d^4(\omega,Y_i)\right] - \E[w(x,X_i;\eta_0)d^2(\omega,Y_i)]^2 + o_{\Prob}(1)\\
&\stackrel{\Prob}{\to} \Var(w(x,X_i;\eta_0)d^2(\omega,Y_i))=: V(\omega). 
\end{align*}

\vspace{7pt}
\noindent
{\bf (Condition (iii))}
\begin{align*}
&{1 \over m}\E\left[\max_{1 \leq i \leq m}\left|w(x,X_i;\eta_0)d^2(\omega,Y_i) - \E[w(x,X_i;\eta_0)d^2(\omega,Y_i)]\right|^2\right]\\
&\leq {2 \over m}\left\{\E\left[\max_{1 \leq i\leq m}\left|w(x,X_i;\eta_0)d^2(\omega,Y_i)\right|^2\right] + \E[w(x,X_i;\eta_0)d^2(\omega,Y_i)]^2\right\} \lesssim {1 \over m}.  
\end{align*}

\vspace{7pt}
\noindent
{\bf Verification of Assumption \ref{ass:2}}

\vspace{7pt}
\noindent
{\bf (Condition (i))} 
\begin{align*}
&\left|{1 \over \sqrt{m}}\sum_{i=1}^m \left\{w(x,X_i;\hat{\eta})d^2(\omega, Y_i) - w(x,X_i;\eta_0)d^2(\omega, Y_i)\right\}\right|\\
&\leq \sqrt{m}\max_{1 \leq i \leq m}d^2(\omega,Y_i)\left|w(x,X_i;\hat{\eta}) - w(x,X_i;\eta_0)\right| = O_{\Prob}(\sqrt{m/n}). 
\end{align*}

\vspace{7pt}
\noindent
{\bf (Condition (ii))}
\begin{align*}
&{\sqrt{m} \over n}\sum_{i=1}^n \left|w(x,X_i;\hat{\eta})d^2(\hat m_\oplus(x),Y_i) - w(x,X_i;\eta_0)d^2(m_\oplus(x),Y_i)\right|\\
&\leq \sqrt{m}\max_{1 \leq i \leq n}\left|w(x,X_i;\hat{\eta})d^2(\hat m_\oplus(x), Y_i) - w(x,X_i;\eta_0)d^2(m_\oplus(x), Y_i)\right|\\
&=O_{\Prob}\left(\sqrt{{m \over n}}\right) + O_{\Prob}\left(\sqrt{{m \over n^{1 \over \beta-1}}}\right)=o_{\Prob}(1).
\end{align*}

\vspace{7pt}
\noindent
{\bf (Condition (iii))}
\begin{align*}
&{\sqrt{m} \over n}\sum_{i=1}^n \left\{w(x,X_i;\eta_0)d^2(m_\oplus(x),Y_i) - \E[w(x,X_i;\eta_0)d^2(m_\oplus(x),Y_i)]\right\}\\
&= O_{\Prob}(\sqrt{m/n}) = o_{\Prob}(1).
\end{align*}

\vspace{7pt}
\noindent
{\bf Verification of Assumption \ref{ass:COIN-var}}

\vspace{7pt}
\noindent
{\bf (Condition (i))} 

This follows from 
\begin{align*}
&{1 \over n}\sum_{i=1}^n \{w(x,X_i;\eta_0)d^2(\omega, Y_i) - \E[w(x,X_1;\eta_0)d^2(\omega,Y_1)]\}^2\stackrel{\mathrm{P}}{\to} \Var(w(x,X_1;\eta_0)d^2(\omega,Y_1)),\\ 
&{1 \over n}\sum_{i=1}^n w(x,X_i;\eta_0)d^2(\omega,Y_i) \stackrel{\mathrm{P}}{\to} \E[w(x,X_1;\eta_0)d^2(\omega,Y_1)].
\end{align*}

\vspace{7pt}
\noindent
{\bf (Condition (ii))} 

Note that 
\begin{align*}
&\max_{1 \leq i \leq n}|w(x,X_i;\hat{\eta})d^2(\hat m_\oplus(x),Y_i)-w(x,X_i;\eta_0)d^2(m_\oplus(x),Y_i)|\\
&\leq \sup_{x,z \in \mathcal{X},\eta \in \Gamma}\!\!\!\!\!\!|w(x,z;\eta)| \max_{1 \leq i \leq n}|d^2(\hat m_\oplus(x),Y_i)-d^2(m_\oplus(x),Y_i)|\\
&\qquad + \max_{1 \leq i \leq n}d^2(m_\oplus(x),Y_i)|w(x,X_i;\hat{\eta}) - w(x,X_i;\eta_0)|\\
&\lesssim d(\hat m_\oplus(x),m_\oplus(x)) + O_{\Prob}(n^{-1/2}) = o_{\Prob}(1).
\end{align*}
Then we can verify Condition (ii) by applying the same argument to verify Assumption \ref{ass:COIN-var}(ii) in the proof of Proposition \ref{prp:FM-inf}. 

\vspace{7pt}
\noindent
{\bf Verification of Assumption \ref{ass:3}}

We can verify Assumption \ref{ass:3} by applying an argument analogous to that used for Assumption \ref{ass:COIN-var}(ii). 

\subsubsection{Proof of Proposition \ref{prp:GFR-unif}}\quad 

For a probability measure $\mathcal{Q}$ on a measurable space $(S,\mathcal{S})$ and a class of measurable functions $\mathcal{F}$ on $S$ such that $\mathcal{F} \subset L^2(\mathcal{Q})$, let $N(\mathcal{F}, \|\cdot\|_{\mathcal{Q},2},\varepsilon)$ denote the $\varepsilon$-covering number for $\mathcal{F}$ with respect to the $L^2(\mathcal{Q})$-seminorm $\|\cdot\|_{\mathcal{Q},2}$. See Section 2.1 in \cite{well:96} for more details.

\vspace{5pt}
\noindent
{\bf (Step 1)} %
Define 
\begin{align*}
&{\tilde{T}_m(m_\oplus(z);z) \over  V^{1/2}(z)} \\
&= {V^{-1/2}(z) \over \sqrt{m}}\sum_{i=1}^m \left\{w(z, X_i;\eta_0)d^2(m_\oplus(z),Y_i) - \E[w(z, X_i;\eta_0)d^2(m_\oplus(z),Y_i)]\right\}\\
&=: {1 \over \sqrt{m}}\sum_{i=1}^m \{f_z(X_i,Y_i) - \E[f_z(X_i,Y_i)]\}=:\mathbb{G}_m(f_z).
\end{align*}
We also define
\[
\mathcal{F}_G = \left\{\left.f_z(\cdot,\cdot): \mathcal{X} \times \mathcal{M}_0 \ni (x,y)  \mapsto V^{-1/2}(z)w(z,x;\eta_0)d^2(m_\oplus(z),y) \in  \mathbb{R}\right| z \in \mathcal{I}\right\}.
\]
In this step, we will show 
\begin{align}\label{lim:GFR-unif1}
\sup_{t \in \mathbb{R}}\left|\Prob\left(\sup_{z \in \mathcal{I}}\mathbb{G}_m(f_z)\leq t\right)-\Prob\left(\sup_{z \in \mathcal{I}}\mathbb{U}_m(f_z)\leq t\right)\right| \to 0\quad \text{as $m \to \infty$}, 
\end{align}
where $\mathbb{U}_m$ is a tight Gaussian random variable in $\ell^\infty(\mathcal{F}_G)$.

Write $g_z(x,y)=w(z,x;\eta_0)d^2(m_\oplus(z),y)$ and let $C_0$ bound $|g_z(x,y)|$ uniformly over $z\in\mathcal I$ and $(x,y)\in\mathcal X\times\mathcal M_0$. Boundedness of the weights and the distance inequality on $\mathcal B$ give
\[\sup_{(x,y)\in\mathcal X\times\mathcal M_0}|g_{z_1}(x,y)-g_{z_2}(x,y)|\leq C\{\|z_1-z_2\|+d(m_\oplus(z_1),m_\oplus(z_2))\}.\]
In particular, with $G_j=g_{z_j}(X,Y)$,
\begin{align*}
|V(z_1)-V(z_2)|&\leq\E|G_1^2-G_2^2|+|\E G_1-\E G_2|\,|\E G_1+\E G_2|\\
&\leq4C_0\E|G_1-G_2|\\
&\leq C\{\|z_1-z_2\|+d(m_\oplus(z_1),m_\oplus(z_2))\}.
\end{align*}
Let $v_0=\inf_{z\in\mathcal I}V(z)>0$. Since $|V(z_1)^{-1/2}-V(z_2)^{-1/2}|\leq\frac12v_0^{-3/2}|V(z_1)-V(z_2)|$, the normalized functions satisfy
\begin{align*}
\sup_{(x,y)\in\mathcal X\times\mathcal M_0}|f_{z_1}(x,y)-f_{z_2}(x,y)|
&\leq v_0^{-1/2}\sup_{(x,y)\in\mathcal X\times\mathcal M_0}|g_{z_1}(x,y)-g_{z_2}(x,y)|\\
&\quad+C_0|V(z_1)^{-1/2}-V(z_2)^{-1/2}|\\
&\leq C\{\|z_1-z_2\|+\|z_1-z_2\|^\gamma\}.
\end{align*}
Here the constants depend on $\mathcal X$, $\mathcal B$, $\eta_0$, $v_0$, and the H\"older bound, but not on $z_1,z_2$. Using this result together with similar arguments as in the proof of Theorem 2 in \cite{andr:94} yields that $\mathcal{F}_G$ is a Vapnik-Chervonenkis (VC) type class with envelope function $F_G(x,y)=F_0$ for some positive constant $F_0$. Then there exist constants $A,v>0$ such that $\sup_\mathcal{Q}N(\mathcal{F}_G,\|\cdot\|_{\mathcal{Q},2},\varepsilon\|F_G\|_{\mathcal{Q},2})\leq(A/\varepsilon)^v$ for all $0<\varepsilon\leq1$ where $\sup_{\mathcal Q}$ is taken over all finitely discrete distributions on $\mathcal X\times\mathcal M_0$. This covering number bound ensures the existence of a tight Gaussian random variable $\mathbb U_m$ in $\ell^\infty(\mathcal F_G)$ with mean zero and the same covariance function as $\{\mathbb G_m(f):f\in\mathcal F_G\}=\{\mathbb G_m(f_z):z\in\mathcal I\}$.
The same entropy bound for $\mathcal F_G\cup(-\mathcal F_G)$ gives $\sup_{z \in \mathcal{I}}|\mathbb G_m(f_z)|=O_{\Prob}(1)$, which is used below.
Furthermore, $\mathcal{F}_G$ %
satisfies Assumptions (A)--(C) in \cite{CCK:16} with $B(f)=0$, $\sigma = b \sim 1$, and $K_m \sim \log m$ in their notations. Then applying Theorem 2.1 in \cite{CCK:16} with $q = 4$ and their coupling parameter set to $\gamma_m^{\mathrm{CCK}}=1/\log m$, distinct from the fixed H\"older exponent $\gamma$, yields that there exists a random variable $U_m \stackrel{d}{=} \sup_{z \in \mathcal{I}}\mathbb{U}_m(f_z)$ such that
\begin{align*}
\left|\sup_{z \in \mathcal{I}}\mathbb{G}_m(f_z) - U_m\right| = O_{\Prob}\left({(\log m)^{5/4} \over m^{1/4}} + {\log m \over m^{1/6}}\right) = o_{\Prob}(1).  
\end{align*}
From this result, there exists a sequence of constants $\delta_m \to 0$ as $m \to \infty$ such that 
\[
\Prob\left(\left|\sup_{z \in \mathcal{I}}\mathbb{G}_m(f_z) - U_m\right| > \delta_m\right) \leq \delta_m.
\]
Since $U_m\stackrel{d}{=} \sup_{z \in \mathcal{I}}\mathbb{U}_m(f_z)$, we have that %
\begin{align*}
\Prob\left(\sup_{z \in \mathcal{I}}\mathbb{G}_m(f_z)\leq t\right) 
&\leq \Prob\left(\sup_{z \in \mathcal{I}}\mathbb{U}_m(f_z)\leq t + \delta_m\right) + \delta_m\\
&\leq \Prob\left(\sup_{z \in \mathcal{I}}\mathbb{U}_m(f_z)\leq t\right) + 4\delta_m\left(1+\E\left[\sup_{z \in \mathcal{I}}|\mathbb{U}_m(f_z)|\right]\right) + \delta_m
\end{align*}
uniformly in $t \in \mathbb{R}$. Here, the second inequality follows from the following anti-concentration inequality for the supremum of the Gaussian process $\mathbb{U}_m$  
\begin{align}\label{neq:G-anti}
\sup_{t \in \mathbb{R},\delta>0}{1 \over \delta}\Prob\left(\left|\sup_{z \in \mathcal{I}}\mathbb{U}_m(f_z)-t\right|\leq \delta\right) \leq 4\left(1+\E\left[\sup_{z \in \mathcal{I}}|\mathbb{U}_m(f_z)|\right]\right). 
\end{align}
See Theorem 2.1 in \cite{CCK:14}. Likewise, we have
\begin{align*}
\Prob\left(\sup_{z \in \mathcal{I}}\mathbb{G}_m(f_z)\leq t\right) 
&\geq \Prob\left(\sup_{z \in \mathcal{I}}\mathbb{U}_m(f_z)\leq t\right) - 4\delta_m\left(1+\E\left[\sup_{z \in \mathcal{I}}|\mathbb{U}_m(f_z)|\right]\right) - \delta_m
\end{align*}
uniformly in $t \in \mathbb{R}$. 
From Dudley's entropy integral bound (cf. Corollary 2.2.9 in \cite{well:96}), we also have 
\begin{align}\label{ineq:GP-sup}
\E\left[\sup_{z \in \mathcal{I}}|\mathbb{U}_m(f_z)|\right] \lesssim \int_0^1 \sqrt{1 + \log(1/\varepsilon)}d\varepsilon \lesssim 1. 
\end{align}
Therefore, we obtain (\ref{lim:GFR-unif1}). 

\vspace{5pt}
\noindent
{\bf(Step 2)} %
Define the multiplier bootstrap processes indexed by $\mathcal{F}_G$
\begin{align*}
\tilde{\mathbb{G}}_m^{*}(f_z) &= {1 \over \sqrt{m}}\sum_{i=1}^m \xi_i\left\{f_z(X_i,Y_i) - {1 \over m}\sum_{j=1}^m f_z(X_j,Y_j)\right\},\\
\mathbb{G}_m^{*}(f_z) &= {1 \over \sqrt{m}}\sum_{i=1}^m \xi_i\{f_z(X_i,Y_i) - \E[f_z(X_i,Y_i)]\}. 
\end{align*}
Note that from the result in Step 1, we have
\begin{align*}
\sup_{z \in \mathcal{I}}|\mathbb{G}_m^{*}(f_z) - \tilde{\mathbb{G}}_m^{*}(f_z)|
&\leq \left|{1 \over m}\sum_{i=1}^m \xi_i\right| \sup_{z \in \mathcal{I}}\left|\mathbb{G}_m(f_z)\right|.
\end{align*}
Conditional on the data, $m^{-1}\sum_{i=1}^m\xi_i$ has variance $m^{-1}$. Since $\sup_{z \in \mathcal{I}}|\mathbb G_m(f_z)|=O_{\Prob}(1)$, the conditional probability that the last bound exceeds $m^{-1/4}$ is at most
\[
m^{-1/2}\sup_{z \in \mathcal{I}}|\mathbb G_m(f_z)|^2=o_{\Prob}(1).
\]
Hence
\begin{align}\label{lim:CCK-asy-neg}
\Prob\left(\left. \sup_{z \in \mathcal{I}}|\mathbb{G}_m^{*}(f_z) - \tilde{\mathbb{G}}_m^{*}(f_z)| > m^{-1/4}\right| \{W_i\}_{i=1}^n\right) \stackrel{\mathrm{P}}{\to} 0. 
\end{align}

In this step, we will show
\begin{align}\label{lim:GFR-unif2}
\sup_{t \in \mathbb{R}}\left|\Prob\left(\left.\sup_{z \in \mathcal{I}}\mathbb{G}_m^{*}(f_z) \leq t\right|\{W_i\}_{i=1}^n\right)-\Prob\left(\sup_{z \in \mathcal{I}}\mathbb{U}_m(f_z) \leq t\right)\right| = o_{\Prob}(1)\quad \text{as $m \to \infty$}. 
\end{align}
By (\ref{lim:CCK-asy-neg}) and Theorem 2.2 in \cite{CCK:16}, with $q=4$ and $\gamma_m^{\mathrm{CCK}}=1/\log m$, there exists a random variable $V_m^{*}$ whose conditional distribution given $\{W_i\}_{i=1}^n$ is identical to the distribution of $\sup_{z \in \mathcal{I}}\mathbb{U}_m(f_z)$, that is, $\Prob(V_m^{*} \leq t|\{W_i\}_{i=1}^n) = \Prob( \sup_{z \in \mathcal{I}}\mathbb{U}_m(f_z)\leq t )$ for all $t \in \mathbb{R}$ almost surely, and such that
\begin{align*}
\left|\sup_{z \in \mathcal{I}}\mathbb{G}_m^*(f_z) - V_m^*\right| = O_{\Prob}\left({(\log m)^{9/4} \over m^{1/4}}\right) = o_{\Prob}(1),
\end{align*}
which implies that there exists a sequence $\delta'_m \to 0$ as $m \to \infty$ such that
\[
\Prob\left(\left.\left|\sup_{z \in \mathcal{I}}\mathbb{G}_m^{*}(f_z) - V_m^{*}\right|>\delta'_m\right|\{W_i\}_{i=1}^n\right) \stackrel{\Prob}{\to} 0.
\]
Since $V_m^{*}|\{W_i\}_{i=1}^n \stackrel{d}{=} \sup_{z \in \mathcal{I}}\mathbb{U}_m(f_z)$, we have
\begin{align*}
\Prob\left(\left.\sup_{z \in \mathcal{I}}\mathbb{G}_m^{*}(f_z) \leq t\right|\{W_i\}_{i=1}^n\right)
&\leq \Prob\left(\left.V_m^{*} \leq t + \delta'_m\right|\{W_i\}_{i=1}^n\right) + o_{\Prob}(1)\\
&= \Prob\left(\sup_{z \in \mathcal{I}}\mathbb{U}_m(f_z) \leq t + \delta'_m\right) + o_{\Prob}(1)\\
&\leq \Prob\left(\sup_{z \in \mathcal{I}}\mathbb{U}_m(f_z) \leq t\right) + o_{\Prob}(1)
\end{align*}
uniformly in $t \in \mathbb{R}$ where the last inequality follows from (\ref{neq:G-anti}) and (\ref{ineq:GP-sup}). Likewise, we have 
\[
\Prob\left(\left.\sup_{z \in \mathcal{I}}\mathbb{G}_m^{*}(f_z) \leq t\right|\{W_i\}_{i=1}^n\right) \geq \Prob\left(\sup_{z \in \mathcal{I}}\mathbb{U}_m(f_z) \leq t\right) - o_{\Prob}(1)
\]
uniformly in $t \in \mathbb{R}$ and thus we obtain (\ref{lim:GFR-unif2}). 

\vspace{5pt}
\noindent
{\bf(Step 3)} %
In this step, we will show 
\begin{align}\label{lim:GFR-unif3}
\sup_{z \in \mathcal{I}}\left|\mathbb{G}_m^{*}(f_z) - \mathbb{G}_m^{*}(\hat{f}_z)\right| = o_{\Prob}\left(1\right), 
\end{align}
where 
\begin{align*}
\mathbb{G}_m^{*}(\hat{f}_z) &= {V^{-1/2}(z) \over \sqrt{m}}\sum_{i=1}^m \xi_i\{w(z,X_i;\hat{\eta})d^2(\hat{m}_\oplus(z),Y_i) - Q_n(\hat{m}_\oplus(z);\hat{\eta})\}.
\end{align*}
Applying a similar argument in Step 1, we can see that
\begin{align}
&\sup_{z \in \mathcal{I}}\left|{1 \over n}\sum_{i=1}^n w(z,X_i;\eta_0)d^2(m_\oplus(z),Y_i) - \E[w(z,X_i;\eta_0)d^2(m_\oplus(z),Y_i)]\right|=O_{\Prob}(n^{-1/2}), \label{eq:GFR-sup1}\\%
&\sup_{z \in\mathcal{I}}\left|{1 \over n}\sum_{i=1}^n w(z,X_i;\eta_0)^2d^4(m_\oplus(z),Y_i) - \E[w(z,X_i;\eta_0)^2d^4(m_\oplus(z),Y_i)]\right|=O_{\Prob}(n^{-1/2}). \label{eq:GFR-sup2}%
\end{align}
Observe that 
\begin{align*}
&\left|\mathbb{G}_m^{*}(f_z) - \mathbb{G}_m^{*}(\hat{f}_z)\right| \\
&\leq {1 \over \inf_{z \in \mathcal{I}}V^{1/2}(z)}\left|{1 \over \sqrt{m}}\sum_{i=1}^m \xi_i\left\{w(z,X_i;\eta_0)d^2(m_\oplus(z),Y_i) - w(z,X_i;\hat{\eta})d^2(\hat{m}_\oplus(z),Y_i)\right\}\right|\\
&\quad + {1 \over \inf_{z \in \mathcal{I}}V^{1/2}(z)}\left|{1 \over \sqrt{m}}\sum_{i=1}^m \xi_i\right|\\
&\qquad \times\left|\E[w(z,X_j;\eta_0)d^2(m_\oplus(z),Y_j)] - {1 \over n}\sum_{j=1}^n w(z,X_j;\hat{\eta})d^2(\hat{m}_\oplus(z),Y_j)\right|\\
&= : I_1(z) + I_2(z). 
\end{align*}
For $I_1(z)$, we have
\begin{align*}
\sup_{z \in \mathcal{I}}|I_1(z)| 
&\lesssim \sup_{z \in \mathcal{I}}\left|{1 \over \sqrt{m}}\sum_{i=1}^m \xi_iw(z,X_i;\eta_0)\left\{d^2(m_\oplus(z),Y_i) - d^2(\hat{m}_\oplus(z),Y_i)\right\}\right|\nonumber \\
&\quad + \sup_{z \in \mathcal{I}}\left|{1 \over \sqrt{m}}\sum_{i=1}^m \xi_id^2(\hat{m}_\oplus(z),Y_i)\left\{w(z,X_i;\eta_0) - w(z,X_i;\hat{\eta})\right\}\right| \nonumber\\
&=: I_{11} + I_{12}.
\end{align*}
For $I_{11}$, we have
\begin{align}\label{ineq:GFR-unif1}
I_{11}&\lesssim \left({1 \over \sqrt{m}}\sum_{i=1}^m|\xi_i|\right)\sup_{x,z \in \mathcal{X}}|w(z,x;\eta_0)|\sup_{z \in \mathcal{I}}d(m_\oplus(z),\hat{m}_\oplus(z)) \nonumber\\
&= O_{\Prob}(m^{1/2}) \times O_{\Prob}(n^{-{1 \over 2(\beta'-1)}}) = o_{\Prob}(1).
\end{align}
For $I_{12}$, we have
\begin{align}\label{ineq:GFR-unif1-1}
I_{12}&\lesssim \left({1 \over \sqrt{m}}\sum_{i=1}^m|\xi_i|\right)\sup_{z,x \in \mathcal{X}}|w(z,x;\eta_0) - w(z,x;\hat{\eta})|= O_{\Prob}(\sqrt{m/n}) = o_{\Prob}(1). 
\end{align}
For $I_2(z)$, we have
\begin{align}\label{ineq:GFR-unif2}
\sup_{z \in \mathcal{I}}|I_2(z)|
&\lesssim \left|{1 \over \sqrt{m}}\sum_{i=1}^m \xi_i\right|\Biggl\{\sup_{z \in \mathcal{I}}\Biggl|\E[w(z,X_j;\eta_0)d^2(m_\oplus(z),Y_j)] \nonumber\\
&\qquad - {1 \over n}\sum_{j=1}^n w(z,X_j;\eta_0)d^2(m_\oplus(z),Y_j)\Biggr| \nonumber\\
&\qquad +\sup_{z \in \mathcal{I}} \Biggl|{1 \over n}\sum_{j=1}^n \bigl\{w(z,X_j;\eta_0)d^2(m_\oplus(z),Y_j) \nonumber\\
&\qquad\qquad -w(z,X_j;\hat{\eta})d^2(\hat{m}_\oplus(z),Y_j)\bigr\}\Biggr|\Biggr\} \nonumber\\
&= O_{\Prob}(n^{-1/2})%
+ O_{\Prob}(n^{-{1 \over 2(\beta'-1)}} + n^{-1/2}) = o_{\Prob}(1).
\end{align}
For the first equality, we used (\ref{eq:GFR-sup1}). Combining (\ref{ineq:GFR-unif1}), (\ref{ineq:GFR-unif1-1}), and (\ref{ineq:GFR-unif2}), we obtain (\ref{lim:GFR-unif3}).

\vspace{5pt}
\noindent
{\bf(Step 4)} In this step, we will show
\begin{align}\label{lim:GFR-unif4}
\sup_{z \in \mathcal{I}}\left|\hat{\mathbb{G}}_m^{*}(\hat{f}_z) - \mathbb{G}_m^{*}(\hat{f}_z)\right| = o_{\Prob}(1), 
\end{align}
where $\hat{\mathbb{G}}_m^{*}(\hat{f}_z) = {V^{1/2}(z) \over \hat{V}^{1/2}(z)}\mathbb{G}_m^{*}(\hat{f}_z)$. 

Observe that
\begin{align*}
\sup_{z \in \mathcal{I}}\left|\hat{\mathbb{G}}_m^{*}(\hat{f}_z) - \mathbb{G}_m^{*}(\hat{f}_z)\right| 
&\leq \sup_{z \in \mathcal{I}}\left|{V^{1/2}(z) \over \hat{V}^{1/2}(z)} - 1\right|\sup_{z \in \mathcal{I}}|\mathbb{G}_m^{*}(\hat{f}_z)|\\
&\leq \sup_{z \in \mathcal{I}}\left|{V(z) \over \hat{V}(z)} - 1\right|\left\{\sup_{z \in \mathcal{I}}|\mathbb{G}_m^{*}(f_z)| + \sup_{z \in \mathcal{I}}|\mathbb{G}_m^{*}(f_z) - \mathbb{G}_m^{*}(\hat{f}_z)|\right\}\\
&= o_{\Prob}(1) \times O_{\Prob}\left(1 \right) = o_{\Prob}(1).
\end{align*}
For the first equality, we used (\ref{lim:GFR-unif3}) and $\sup_{z \in \mathcal{I}}|\hat{V}(z) - V(z)| = o_{\Prob}(1)$, which can be verified by using (\ref{eq:GFR-sup2}). 

\vspace{5pt}
\noindent
{\bf(Step 5)} %
Combining (\ref{lim:GFR-unif3}) and (\ref{lim:GFR-unif4}), we have 
\[
\sup_{z \in \mathcal{I}}\left|\hat{\mathbb{G}}_m^{*}(\hat{f}_z) - \mathbb{G}_m^{*}(f_z)\right| = o_{\Prob}(1). 
\]
In view of the proof of (\ref{lim:GFR-unif2}), we have that 
\[
\sup_{t \in \mathbb{R}}\left|\Prob\left(\left.\sup_{z \in \mathcal{I}}\hat{\mathbb{G}}_m^{*}(\hat{f}_z)\leq t\right|\{W_i\}_{i=1}^n\right) - \Prob\left(\sup_{z \in \mathcal{I}}\mathbb{U}_m(f_z) \leq t\right)\right| \stackrel{\Prob}{\to} 0\quad \text{as $n \to \infty$}.
\]
Therefore, the conclusion follows from (\ref{lim:GFR-unif1}). 

\subsubsection{Proof of Proposition \ref{prp:GFR-unif-boot}}\quad

Note that
\[m_\oplus(z) \in \mathfrak{C}_{1-\alpha}(z)\ \text{for all }z \in \mathcal{I}\quad \Longleftrightarrow\quad \sup_{z \in \mathcal{I}}\frac{T_{m,n}(m_\oplus(z);z)}{\hat{V}^{1/2}(z)}\leq \hat{\mathfrak{c}}_{1-\alpha}.\]

Applying a similar argument in Step 3 in the proof of Proposition \ref{prp:GFR-unif}, we have
\begin{align*}
&\sup_{z \in \mathcal{I}}\left|{\tilde{T}_m(m_\oplus(z);z) \over V^{1/2}(z)}-{T_{m,n}(m_\oplus(z);z) \over \hat{V}^{1/2}(z)}\right|\\
&\leq {1 \over \inf_{z \in \mathcal{I}}\hat{V}^{1/2}(z)}\sup_{z \in \mathcal{I}}|\tilde{T}_m(m_\oplus(z);z) - T_{m,n}(m_\oplus(z);z)|\\
&\quad + \sup_{z \in \mathcal{I}}\left|{{V^{1/2}(z)} \over \hat{V}^{1/2}(z)}-1\right|\sup_{z \in \mathcal{I}}|\mathbb{G}_m(f_z)|\\
&\lesssim \sup_{z \in \mathcal{I}}\left|{1 \over \sqrt{m}}\sum_{i=1}^m \left\{w(z,X_i;\eta_0)d^2(m_\oplus(z),Y_i) - w(z,X_i;\hat{\eta})d^2(m_\oplus(z),Y_i)\right\}\right|\\
&\quad + \sqrt{m}\sup_{z \in \mathcal{I}}\left|\E[w(z,X_j;\eta_0)d^2(m_\oplus(z),Y_j)] - {1 \over n}\sum_{j=1}^n w(z,X_j;\hat{\eta})d^2(\hat{m}_\oplus(z),Y_j)\right| + o_{\Prob}(1)\\
&= O_{\Prob}\left(\sqrt{m}\left\{%
n^{-1/2} + n^{-{1 \over 2(\beta'-1)}}\right\}\right) + o_{\Prob}(1) = o_{\Prob}(1).
\end{align*}
Recall $\tilde{T}_m(m_\oplus(z);z)/V^{1/2}(z) = \mathbb{G}_m(f_z)$. This and (\ref{lim:GFR-unif1}) yield that there exists a sequence of constants $\varepsilon_{n,1} \to 0$ such that
\[
\sup_{t \in \mathbb{R}}\left|\Prob\left(\sup_{z \in \mathcal{I}}\{T_{m,n}(m_\oplus(z);z)/\hat{V}^{1/2}(z)\}\leq t\right)-\Prob\left(\sup_{z \in \mathcal{I}}\mathbb{U}_m(f_z)\leq t\right)\right| \leq \varepsilon_{n,1}.
\]
Moreover, the result of Step 5 in the proof of Proposition \ref{prp:GFR-unif} yields that there exists a sequence of constants $\varepsilon_{n,2} \to 0$ such that with probability greater than $1-\varepsilon_{n,2}$, 
\[
\sup_{t \in \mathbb{R}}\left|\Prob\left(\left.\sup_{z \in \mathcal{I}}\hat{\mathbb{G}}_m^{*}(\hat{f}_z)\leq t\right|\{W_i\}_{i=1}^n\right)-\Prob\left(\sup_{z \in \mathcal{I}}\mathbb{U}_m(f_z)\leq t\right)\right| \leq \varepsilon_{n,2}.
\]
Let $\Omega_n$ denote the event on which these inequalities hold and let $\mathfrak{c}_{1-\alpha}$ denote the $(1-\alpha)$-th quantile of $\sup_{z \in \mathcal{I}}\mathbb{U}_m(f_z)$. Note that $\lim_{n \to \infty}\Prob(\Omega_n)=1$. Define $\varepsilon'_n = \max\{\varepsilon_{n,1}, \varepsilon_{n,2}\}$. Then on $\Omega_n$, we have
\[
\Prob\left(\left.\sup_{z \in \mathcal{I}}\hat{\mathbb{G}}_m^{*}(\hat{f}_z)\leq \mathfrak{c}_{1-\alpha + \varepsilon'_n}\right|\{W_i\}_{i=1}^n\right) \geq \Prob\left(\sup_{z \in \mathcal{I}}\mathbb{U}_m(f_z)\leq \mathfrak{c}_{1-\alpha + \varepsilon'_n}\right)-\varepsilon'_n = 1-\alpha. 
\]
This yields on $\Omega_n$, $\hat{\mathfrak{c}}_{1-\alpha} \leq \mathfrak{c}_{1-\alpha+\varepsilon'_n}$. Likewise, we can show that $\mathfrak{c}_{1-\alpha-\varepsilon'_n} \leq \hat{\mathfrak{c}}_{1-\alpha}$ on $\Omega_n$. Then we have
\begin{align*}
&\Prob\left(\sup_{z \in \mathcal{I}}\{T_{m,n}(m_\oplus(z);z)/\hat{V}^{1/2}(z)\}\leq \hat{\mathfrak{c}}_{1-\alpha}\right)\\
&\leq\Prob\left(\sup_{z \in \mathcal{I}}\{T_{m,n}(m_\oplus(z);z)/\hat{V}^{1/2}(z)\}\leq \mathfrak{c}_{1-\alpha+\varepsilon'_n}\right) + \Prob(\Omega_n^c)\\
&=\Prob\left(\sup_{z \in \mathcal{I}}\mathbb{U}_m(f_z)\leq \mathfrak{c}_{1-\alpha + \varepsilon'_n}\right) + o(1)\\
&= 1-\alpha + \varepsilon'_n + o(1) = 1-\alpha + o(1). 
\end{align*}
To obtain the second equation, we used the continuity of the distribution of $\sup_{z \in \mathcal{I}}\mathbb{U}_m(f_z)$, which follows from (\ref{neq:G-anti}). Likewise, we have
\begin{align*}
&\Prob\left(\sup_{z \in \mathcal{I}}\{T_{m,n}(m_\oplus(z);z)/\hat{V}^{1/2}(z)\}\leq \hat{\mathfrak{c}}_{1-\alpha}\right)\\
&\geq\Prob\left(\sup_{z \in \mathcal{I}}\{T_{m,n}(m_\oplus(z);z)/\hat{V}^{1/2}(z)\}\leq \mathfrak{c}_{1-\alpha-\varepsilon'_n}\right) - \Prob(\Omega_n^c)\\
&=1-\alpha-\varepsilon'_n+o(1)=1-\alpha+o(1).
\end{align*}
Therefore, we obtain the desired result. 

\subsection{Proofs for Section \ref{subsec:LFR}}

\subsubsection{Proof of Proposition \ref{prp:LFR:inf}}\label{app:LFR}\quad 

Recall $\omega_\infty=\ell_\oplus(x)$, $\hat{\omega} = \hat{\ell}_\oplus(x)$, and $\kappa_r = \int z^rK(z)dz$. Note that
\[
\tilde{q}_m(\omega,W_i;\eta_{0,m}) = w_{h_m}(x,X_i;\eta_{0,m})d^2(\omega,Y_i) - \E[w_{h_m}(x,X_i;\eta_{0,m})d^2(\omega,Y_i)].
\]
Observe that for $\omega,\omega_1,\omega_2 \in \mathcal B$, $\eta=(h_m\nu_1/\rho^2,\nu_2/\rho^2)$, and $\eta_k=(h_m\nu_{k,1}/\rho_k^2,\nu_{k,2}/\rho_k^2) \in \mathbb{R}\times(0,\infty)$, $k=1,2$,
\begin{align*}
&\left|w_{h_m}(x,X_i;\eta)d^2(\omega_1,Y_i)-w_{h_m}(x,X_i;\eta)d^2(\omega_2,Y_i)\right|\\
&\leq 2D_{\mathcal B}\left\{\left|\frac{\nu_2}{\rho^2}\right|+\left|\frac{\nu_1}{\rho^2}\right||X_i-x|\right\}|K_{h_m}(X_i-x)|d(\omega_1,\omega_2)
\end{align*}
and
\begin{align*}
&\left|w_{h_m}(x,X_i;\eta_1)d^2(\omega,Y_i)-w_{h_m}(x,X_i;\eta_2)d^2(\omega,Y_i)\right|\\
&\leq D_{\mathcal B}^2\left\{\left|\frac{\nu_{1,2}}{\rho_1^2}-\frac{\nu_{2,2}}{\rho_2^2}\right|+\left|\frac{\nu_{1,1}}{\rho_1^2}-\frac{\nu_{2,1}}{\rho_2^2}\right||X_i-x|\right\}|K_{h_m}(X_i-x)|.
\end{align*}

We also note that
\begin{align*}
&{\hat{\mu}_2 \over \hat{\sigma}_0^2} - {\mu_2 \over \sigma_0^2}= O_{\Prob}\left({1 \over \sqrt{nh_m}}\right),\ 
{\hat{\mu}_1 \over \hat{\sigma}_0^2} - {\mu_1 \over \sigma_0^2}= O_{\Prob}\left({1 \over \sqrt{nh_m^3}}\right). 
\end{align*}

Now we verify Assumptions \ref{ass:0}, \ref{ass:2}, \ref{ass:COIN-var}, \ref{ass:4}, and \ref{ass:3}. 

\noindent
{\bf Verification of Assumption \ref{ass:0}}

\vspace{7pt}
\noindent
{\bf (Condition (i))}

Observe that
\begin{align}\label{ineq:A21-C1-1}
&{\sqrt{mh_m} \over m}\max_{1 \leq i \leq m}\left| w_{h_m}(x,X_i;\eta_{0,m})d^2(\omega,Y_i) - \E[w_{h_m}(x,X_i;\eta_{0,m})d^2(\omega,Y_i)]\right| \nonumber \\
&\leq \sqrt{{h_m \over m}}\max_{1 \leq i \leq m}\left| w_{h_m}(x,X_i;\eta_{0,m})d^2(\omega,Y_i)\right|\nonumber \\ 
&\quad+ \sqrt{{h_m \over m}}\left|\E[w_{h_m}(x,X_i;\eta_{0,m})d^2(\omega,Y_i)]-\E[d^2(\omega,Y_i)|X_i=x]\right| \nonumber\\
&\quad + \sqrt{{h_m \over m}}\E[d^2(\omega,Y_i)|X_i=x]\nonumber\\
&\leq \sqrt{{h_m \over m}}\max_{1 \leq i \leq m}\left| w_{h_m}(x,X_i;\eta_{0,m})d^2(\omega,Y_i)\right| + \sqrt{{h_m \over m}}O(h_m^2) + O\left(\sqrt{{h_m \over m}}\right)\nonumber\\
&\lesssim \sqrt{{h_m \over m}}\max_{1 \leq i \leq m}\left| w_{h_m}(x,X_i;\eta_{0,m})d^2(\omega,Y_i)\right| + o(1). 
\end{align}
For the second inequality, we used 
\begin{align}\label{eq:Qm-Q-LFR}
\sup_{\omega \in \mathcal{B}}|\E[w_{h_m}(x,X_1;\eta_{0,m})d^2(\omega,Y_1)] - \E[d^2(\omega,Y_1)|X_1=x]| = O(h_m^2)
\end{align}
for every fixed bounded set $\mathcal B\subset\mathcal M$, which follows from Lemma 1 in \cite{mull:19:6}. See also the proof of Theorem 3 in their paper for more details.

Applying Lemma 2.2.2 in \cite{well:96}, for $p>2$, we have
\begin{align}\label{ineq:A21-C1-2}
&\E\left[\max_{1 \leq i \leq m}\left| w_{h_m}(x,X_i;\eta_{0,m})d^2(\omega,Y_i)\right|\right]\nonumber\\ 
&\leq m^{1/p}\max_{1 \leq i\leq m}\E\left[ |w_{h_m}(x,X_i;\eta_{0,m})|^pd^{2p}(\omega,Y_i)\right]^{1/p}\nonumber\\
&\lesssim m^{1/p}\E[|w_{h_m}(x,X_i;\eta_{0,m})|^p]^{1/p}\nonumber\\
&\lesssim m^{1/p}\E\left[\left\{\left|{\mu_2 \over \sigma_0^2}\right|^p + \left|{\mu_1 \over \sigma_0^2}\right|^p|X_i - x|^p\right\}|K_{h_m}(X_i - x)|^p\right]^{1/p}\nonumber\\
&\lesssim m^{1/p}\left\{\E\left[|K_{h_m}(X_i - x)|^p\right] + h_m^{-p}\E\left[|X_i - x|^p|K_{h_m}(X_i - x)|^p\right]\right\}^{1/p}\nonumber\\
&\lesssim m^{1/p}\left(h_m^{-(p-1)}\right)^{1/p} = m^{1/p}h_m^{1/p-1}. 
\end{align}
Combining (\ref{ineq:A21-C1-1}) and (\ref{ineq:A21-C1-2}) with $p=4$, we have
\begin{align*}
\sqrt{{h_m \over m}}\E\left[\max_{1 \leq i \leq m}\left| w_{h_m}(x,X_i;\eta_{0,m})d^2(\omega,Y_i)\right|\right] 
&\lesssim (mh_m)^{-1/4} = o(1). 
\end{align*}
Applying Markov's inequality, this yields
\[
\sqrt{{h_m \over m}}\max_{1 \leq i \leq m}\left| w_{h_m}(x,X_i;\eta_{0,m})d^2(\omega,Y_i)\right| = o_{\Prob}(1). 
\]
Therefore, we have
\begin{align*}
&\sqrt{{h_m \over m}}\max_{1 \leq i \leq m}\left| w_{h_m}(x,X_i;\eta_{0,m})d^2(\omega,Y_i) - \E[w_{h_m}(x,X_i;\eta_{0,m})d^2(\omega,Y_i)]\right| \stackrel{\Prob}{\to} 0. 
\end{align*}

\vspace{7pt}
\noindent
{\bf (Condition (ii))}

Observe that
\begin{align}\label{eq:A21-C2-1}
&{h_m \over m}\sum_{i=1}^m \left\{w_{h_m}(x,X_i;\eta_{0,m})d^2(\omega,Y_i) - \E[w_{h_m}(x,X_i;\eta_{0,m})d^2(\omega,Y_i)]\right\}^2 \nonumber \\
&={h_m \over m}\sum_{i=1}^mw_{h_m}(x,X_i;\eta_{0,m})^2d^4(\omega,Y_i) \nonumber \\
&\quad -2{h_m \over m}\sum_{i=1}^mw_{h_m}(x,X_i;\eta_{0,m})d^2(\omega,Y_i) \E[w_{h_m}(x,X_i;\eta_{0,m})d^2(\omega,Y_i)] \nonumber \\
&\quad +  h_m\E[w_{h_m}(x,X_i;\eta_{0,m})d^2(\omega,Y_i)]^2. 
\end{align}

Note that 
\begin{align}
&{1 \over m}\E\left[w_{h_m}(x,X_i;\eta_{0,m})^2d^4(\omega,Y_i)\right] \lesssim {1 \over m}\E[w_{h_m}(x,X_i;\eta_{0,m})^2]\nonumber \\
&\lesssim {1 \over m}\left\{\left|{\mu_2 \over \sigma_0^2}\right|^2\E[|K_{h_m}(X_i - x)|^2] + \left|{\mu_1 \over \sigma_0^2}\right|^2\E[|X_i - x|^2|K_{h_m}(X_i - x)|^2]\right\} \nonumber\\
&\lesssim {1 \over mh_m}. \label{ineq:AC21-C2-2}\\
&{h_m^2 \over m}\E\left[w_{h_m}(x,X_i;\eta_{0,m})^4d^8(\omega,Y_i)\right] \lesssim {h_m^2 \over m}\E[w_{h_m}(x,X_i;\eta_{0,m})^4] \nonumber \\
&\lesssim {h_m^2 \over m}\left\{\left|{\mu_2 \over \sigma_0^2}\right|^4\E[|K_{h_m}(X_i - x)|^4] + \left|{\mu_1 \over \sigma_0^2}\right|^4\E[|X_i - x|^4|K_{h_m}(X_i - x)|^4]\right\} \nonumber\\
&\lesssim {h_m^2 \over m}h_m^{-3}= {1 \over mh_m}. \label{ineq:AC21-C2-3}
\end{align}
Applying (\ref{ineq:AC21-C2-2}) and (\ref{ineq:AC21-C2-3}), for any $\varepsilon>0$, we have
\begin{align}
&\Prob\left(\left|{1 \over m}\sum_{i=1}^m \{w_{h_m}(x,X_i;\eta_{0,m})d^2(\omega,Y_i)-\E[w_{h_m}(x,X_i;\eta_{0,m})d^2(\omega,Y_i)]\}\right|>\varepsilon\right) \nonumber \\
&\leq \frac{1}{m\varepsilon^2}\Var\left(w_{h_m}(x,X_i;\eta_{0,m})d^2(\omega,Y_i)\right) \nonumber\\
&\leq\frac{1}{m\varepsilon^2}\E\left[w_{h_m}(x,X_i;\eta_{0,m})^2d^4(\omega,Y_i)\right]\lesssim \frac{1}{mh_m\varepsilon^2}.\label{ineq:AC21-C2-4}\\
&\Prob\left(\left|{h_m \over m}\sum_{i=1}^m \{w_{h_m}(x,X_i;\eta_{0,m})^2d^4(\omega,Y_i)-\E[w_{h_m}(x,X_i;\eta_{0,m})^2d^4(\omega,Y_i)]\}\right|>\varepsilon\right) \nonumber \\
&\leq \frac{h_m^2}{m\varepsilon^2}\E\left[w_{h_m}(x,X_i;\eta_{0,m})^4d^8(\omega,Y_i)\right]\lesssim \frac{1}{mh_m\varepsilon^2}.\label{ineq:AC21-C2-5}
\end{align}
Combining (\ref{eq:A21-C2-1}), (\ref{ineq:AC21-C2-4}), and (\ref{ineq:AC21-C2-5}), we have
\begin{align*}
&{h_m \over m}\sum_{i=1}^m \left\{w_{h_m}(x,X_i;\eta_{0,m})d^2(\omega,Y_i) - \E[w_{h_m}(x,X_i;\eta_{0,m})d^2(\omega,Y_i)]\right\}^2\\
&=h_m\E\left[w_{h_m}(x,X_i;\eta_{0,m})^2d^4(\omega,Y_i)\right]  -  h_m\E[w_{h_m}(x,X_i;\eta_{0,m})d^2(\omega,Y_i)]^2 + o_{\Prob}(1)\\
&= h_m\E\left[w_{h_m}(x,X_i;\eta_{0,m})^2d^4(\omega,Y_i)\right]  - O(h_m) + o_{\Prob}(1).
\end{align*}
For the last equality, we used (\ref{eq:Qm-Q-LFR}). Define
\[\tau_{j,2}(y)=\E\!\left[\left.h_m^{-1}K^2\!\left(\frac{X_1-x}{h_m}\right)(X_1-x)^j\,\right|Y_1=y\right],\qquad j=0,1,2.\]
Using Lemma 1 in \cite{mull:19:6},
\begin{align*}
&\int {\{\mu_2 - \mu_1(z-x)\}^2 \over \sigma_0^4 h_m}K^2\left({z - x \over h_m}\right)dF_{X|Y=y}(z)\\
&={\mu_2^2 \tau_{0,2}(y) - 2\mu_2\mu_1\tau_{1,2}(y) + \mu_1^2 \tau_{2,2}(y) \over \sigma_0^4}\\
&= {h_m^4f_X^2(x)g_y(x) \int (\kappa_2 - \kappa_1 u)^2K^2(u)du + O(h_m^5) \over  h_m^4 f_X^4(x)(\kappa_0\kappa_2 - \kappa_1^2)^2 + O(h_m^5)}\\
&=  {\int (\kappa_2 - \kappa_1 u)^2K^2(u)du \over (\kappa_0\kappa_2 - \kappa_1^2)^2 f_X(x)}{g_y(x) \over f_X(x)} + O(h_m)
\end{align*}
uniformly over $y \in \mathcal{M}_0$. Then we have
\begin{align*}
&h_m\E\left[w_{h_m}(x,X_i;\eta_{0,m})^2d^4(\omega,Y_i)\right]\\
&= \int \!\!\left\{\!\int \! {\{\mu_2 - \mu_1(z-x)\}^2 \over \sigma_0^4 h_m}K^2 \!\left({z - x \over h_m}\right)\!dF_{X|Y=y}(z) \!\right\}\!d^4(\omega, y)dF_Y(y)\\
&= {\int (\kappa_2 - \kappa_1 u)^2K^2(u)du \over (\kappa_0\kappa_2 - \kappa_1^2)^2 f_X(x)}\int d^4(\omega,y){g_y(x) \over f_X(x)}dF_Y(y) + O(h_m)\\
&= {\int (\kappa_2 - \kappa_1 u)^2K^2(u)du \over (\kappa_0\kappa_2 - \kappa_1^2)^2 f_X(x)}\int d^4(\omega,y)dF_{Y|X=x}(y) + O(h_m)\\
&\to {\int (\kappa_2-\kappa_1 u)^2K^2(u)du \over (\kappa_0\kappa_2-\kappa_1^2)^2}{\E[d^4(\omega, Y_i)|X_i=x] \over f_X(x)}\quad \text{as $n \to \infty$} . 
\end{align*}
This yields
\begin{align*}
&{h_m \over m}\sum_{i=1}^m \left\{w_{h_m}(x,X_i;\eta_{0,m})d^2(\omega,Y_i) - \E[w_{h_m}(x,X_i;\eta_{0,m})d^2(\omega,Y_i)]\right\}^2\\
&\stackrel{\Prob}{\to} {\int (\kappa_2-\kappa_1 u)^2K^2(u)du \over (\kappa_0\kappa_2-\kappa_1^2)^2}{\E[d^4(\omega, Y_i)|X_i=x] \over f_X(x)} =:V(\omega).
\end{align*}

\vspace{7pt}
\noindent
{\bf (Condition (iii))}

\begin{align*}
&{h_m \over m}\E\left[\max_{1 \leq i \leq m}\left|w_{h_m}(x,X_i;\eta_{0,m})d^2(\omega,Y_i) - \E[w_{h_m}(x,X_i;\eta_{0,m})d^2(\omega,Y_i)]\right|^2\right]\\
&\lesssim {h_m \over m}\left\{\E\left[\max_{1 \leq i \leq m}w_{h_m}(x,X_i;\eta_{0,m})^2d^4(\omega,Y_i)\right] + \E[w_{h_m}(x,X_i;\eta_{0,m})d^2(\omega,Y_i)]^2\right\}\\
&\leq {2h_m \over m}\left\{m^{1/2}\E\left[w_{h_m}(x,X_i;\eta_{0,m})^4d^8(\omega,Y_i)\right]^{1/2} + \E[w_{h_m}(x,X_i;\eta_{0,m})d^2(\omega,Y_i)]^2\right\} \\
&\lesssim {h_m \over m}\left\{m^{1/2}h_m^{-3/2} + 1\right\} 
\lesssim {1 \over \sqrt{mh_m}} + {h_m \over m}
=  o(1). 
\end{align*}

\vspace{7pt}
\noindent
{\bf Verification of Assumption \ref{ass:2}}

\vspace{7pt}
\noindent
{\bf (Condition (i))}

Observe that 
\begin{align*}
&\left|\sqrt{{h_m \over m}}\sum_{i=1}^m \{w_{h_m}(x,X_i;\hat{\eta})d^2(\omega, Y_i) - w_{h_m}(x,X_i;\eta_{0,m})d^2(\omega, Y_i)\}\right| \\
&\lesssim \sqrt{mh_m}{1 \over m}\sum_{i=1}^m\left|w_{h_m}(x,X_i;\hat{\eta})-w_{h_m}(x,X_i;\eta_{0,m})\right| \\
&\leq \sqrt{mh_m}\biggl\{\left|{\hat{\mu}_2 \over \hat{\sigma}_0^2} - {\mu_2 \over \sigma_0^2} \right|\underbrace{{1 \over m}\sum_{i=1}^m|K_{h_m}(X_i - x)|}_{=O_\mathrm{P}(1)}\\
&\qquad + \left|{\hat{\mu}_1 \over \hat{\sigma}_0^2} - {\mu_1 \over \sigma_0^2} \right|\underbrace{{1 \over m}\sum_{i=1}^m|X_i - x||K_{h_m}(X_i - x)|}_{=O_\mathrm{P}(h_m)}\biggr\} \\
&= \sqrt{mh_m}\times O_{\Prob}\left({1 \over \sqrt{nh_m}} + {h_m^{-1} \over \sqrt{nh_m}}h_m\right) = O_\mathrm{P}\left(\sqrt{{m \over n}}\right) = o_\mathrm{P}(1). 
\end{align*}

\vspace{7pt}
\noindent
{\bf (Condition (ii))}

Observe that 
\begin{align}
&\left|{\sqrt{mh_m} \over n}\sum_{i=1}^n \{w_{h_m}(x,X_i;\hat{\eta})d^2(\hat \ell_\oplus(x),Y_i) - w_{h_m}(x,X_i;\eta_{0,m})d^2(\ell_\oplus(x),Y_i)\}\right| \nonumber \\
&\leq {\sqrt{mh_m} \over n}\sum_{i=1}^n \left|w_{h_m}(x,X_i;\hat{\eta})d^2(\hat \ell_\oplus(x),Y_i) - w_{h_m}(x,X_i;\eta_{0,m})d^2(\hat \ell_\oplus(x),Y_i)\right| \nonumber\\
&\quad + {\sqrt{mh_m} \over n}\sum_{i=1}^n \left|w_{h_m}(x,X_i;\eta_{0,m})d^2(\hat \ell_\oplus(x),Y_i) - w_{h_m}(x,X_i;\eta_{0,m})d^2(\ell_\oplus(x),Y_i)\right| \nonumber\\
&\lesssim {\sqrt{mh_m} \over n}\sum_{i = 1}^n |w_{h_m}(x,X_i;\hat{\eta}) - w_{h_m}(x,X_i;\eta_{0,m})| \nonumber\\
&\quad + \max_{1 \leq i \leq n}|d^2(\hat \ell_\oplus(x),Y_i) - d^2(\ell_\oplus(x),Y_i)|\left({\sqrt{mh_m} \over n}\sum_{i=1}^n |w_{h_m}(x,X_i;\eta_{0,m})|\right) \nonumber\\
&\lesssim {\sqrt{mh_m} \over n}\sum_{i = 1}^n |w_{h_m}(x,X_i;\hat{\eta}) - w_{h_m}(x,X_i;\eta_{0,m})| \nonumber\\
&\quad + d(\hat \ell_\oplus(x),\ell_\oplus(x))\left({\sqrt{mh_m} \over n}\sum_{i=1}^n |w_{h_m}(x,X_i;\eta_{0,m})|\right).\label{ineq:AC23-C2-1}
\end{align}

Note that 
\begin{align}
&{\sqrt{mh_m} \over n}\sum_{i = 1}^n |w_{h_m}(x,X_i;\hat{\eta}) - w_{h_m}(x,X_i;\eta_{0,m})| \nonumber \\
&\lesssim \sqrt{mh_m}\biggl\{\left|{\hat{\mu}_2 \over \hat{\sigma}_0^2} - {\mu_2 \over \sigma_0^2}\right|{1 \over n}\sum_{i=1}^n \left|K_{h_m}(X_i - x)\right| \nonumber\\
&\qquad + \left|{\hat{\mu}_1 \over \hat{\sigma}_0^2} - {\mu_1 \over \sigma_0^2}\right|{1 \over n}\sum_{i=1}^n |X_i - x|\left|K_{h_m}(X_i - x)\right|\biggr\} \nonumber\\
&\lesssim \sqrt{mh_m}\times O_{\Prob}\left({1 \over \sqrt{nh_m}} + {h_m^{-1} \over \sqrt{nh_m}}h_m\right) = O_{\Prob}\left(\sqrt{{m \over n}}\right)= o_{\Prob}(1). \label{ineq:AC23-C2-2}
\end{align}

Further, 
\begin{align}
&d(\hat \ell_\oplus(x),\ell_\oplus(x))\left({\sqrt{mh_m} \over n}\sum_{i=1}^n |w_{h_m}(x,X_i;\eta_{0,m})|\right) \nonumber\\
&= O_{\Prob}\left(\{h_m^{{2 \over \beta-1}} + (nh_m)^{-{1 \over 2(\beta-1)}}\}\sqrt{mh_m}\right) \nonumber\\
&= O_{\Prob}\left(m^{{1 \over 2}}h_m^{{2 \over \beta-1} + {1 \over 2}} + m^{{1 \over 2}}n^{-{1 \over 2(\beta-1)}}h_m^{{1 \over 2}-{1 \over 2(\beta-1)}}\right)=o_{\Prob}(1). \label{ineq:AC23-C2-3}
\end{align}

Combining (\ref{ineq:AC23-C2-1})--(\ref{ineq:AC23-C2-3}), we have
\begin{align*}
&{\sqrt{mh_m} \over n}\sum_{i=1}^n \{w_{h_m}(x,X_i;\hat{\eta})d^2(\hat \ell_\oplus(x),Y_i) - w_{h_m}(x,X_i;\eta_{0,m})d^2(\ell_\oplus(x),Y_i)\}
\stackrel{\Prob}{\to} 0.  
\end{align*}

\vspace{7pt}
\noindent
{\bf (Condition (iii))}

Applying a similar argument to obtain (\ref{ineq:AC21-C2-2}), we have
\begin{align*}
&{\sqrt{mh_m} \over n}\sum_{i=1}^n \{w_{h_m}(x,X_i;\eta_{0,m})d^2(\ell_\oplus(x),Y_i) - \E[w_{h_m}(x,X_1;\eta_{0,m})d^2(\ell_\oplus(x),Y_1)]\}\\
&= O_{\Prob}\left(\sqrt{mh_m} \times \sqrt{{1 \over nh_m}}\right) = O_{\Prob}(\sqrt{m/n}) = o_{\Prob}(1). 
\end{align*}

\vspace{7pt}
\noindent
{\bf Verification of Assumption \ref{ass:COIN-var}}

\vspace{7pt}
\noindent
{\bf (Condition (i))}
We can verify Condition (i) by applying an analogous argument to verify Assumption  \ref{ass:0}(ii). 

\vspace{7pt}
\noindent
{\bf (Condition (ii))}

Note that  
\begin{align}
&\sqrt{h_m}\max_{1 \leq i \leq n}|w_{h_m}(x,X_i;\eta_{0,m})|d(\hat \ell_\oplus(x),\ell_\oplus(x)) \nonumber \\
&\lesssim \sqrt{h_m}\max_{1 \leq i \leq n}|w_{h_m}(x,X_i;\eta_{0,m})|\times O_{\Prob}(h_m^{{2 \over \beta-1}} + (nh_m)^{-{1 \over 2(\beta-1)}}) \nonumber \\
&= O_{\Prob}\left(n^{1/p}h_m^{1/p-1/2}\{h_m^{{2 \over \beta-1}} + (nh_m)^{-{1 \over 2(\beta-1)}}\}\right) \nonumber\\
&= O_{\Prob}\left(n^{1 \over p}h_m^{{1 \over p} + {2 \over \beta-1}-{1 \over 2}} + {1 \over n^{{1 \over 2(\beta-1)} -{1 \over p}}h_m^{{1 \over 2(\beta-1)} + {1 \over 2} -{1 \over p}}}\right)=o_{\Prob}(1). \label{ineq:AC24-C1-2}
\end{align}
For the second equality, we applied a similar argument to obtain (\ref{ineq:A21-C1-2}). Further, for $p>2$, 
\begin{align}
&\sqrt{h_m}\max_{1 \leq i \leq n}\left|w_{h_m}(x,X_i;\hat{\eta})d^2(\omega, Y_i)-w_{h_m}(x,X_i;\eta_{0,m})d^2(\omega, Y_i)\right| \nonumber \\
&\lesssim \sqrt{h_m}\max_{1 \leq i \leq n}\left|w_{h_m}(x,X_i;\hat{\eta}) - w_{h_m}(x,X_i;\eta_{0,m})\right| \nonumber \\
&\lesssim \sqrt{h_m}\max_{1 \leq i \leq n}\left\{\left|{\hat{\mu}_2 \over \hat{\sigma}_0^2} - {\mu_2 \over \sigma_0^2} \right| + \left|{\hat{\mu}_1 \over \hat{\sigma}_0^2} - {\mu_1 \over \sigma_0^2} \right||X_i - x|\right\}|K_{h_m}(X_i - x)| \nonumber \\
&= O_{\Prob}\left({\sqrt{h_m}n^{1/p}h_m^{1/p-1} \over \sqrt{nh_m}}\right) = O_{\Prob}\left({n^{1 \over p}h_m^{{1 \over p}} \over n^{{1 \over 2}}h_m}\right)=o_{\Prob}(1). \label{ineq:AC23-C1-2}
\end{align}
Applying (\ref{ineq:AC24-C1-2}) and (\ref{ineq:AC23-C1-2}), we have
\begin{align*}
\sqrt{h_m}\max_{1 \leq i \leq n}|w_{h_m}(x,X_i;\hat{\eta})d^2(\hat \ell_\oplus(x),Y_i)-w_{h_m}(x,X_i;\eta_{0,m})d^2(\ell_\oplus(x),Y_i)| = o_{\Prob}(1).
\end{align*}
Then we can verify Condition (ii) by applying the same argument to verify Assumption \ref{ass:COIN-var}(ii) in the proof of Proposition \ref{prp:FM-inf}. 

\vspace{7pt}
\noindent
{\bf Verification of Assumption \ref{ass:4}}

This follows from (\ref{eq:Qm-Q-LFR}) since $\sqrt{m h_m} h_m^2 \to 0$ as $n \to \infty$.

\vspace{7pt}
\noindent
{\bf Verification of Assumption \ref{ass:3}}

We can verify Assumption \ref{ass:3} by applying an argument analogous to that used for Assumption \ref{ass:COIN-var}(ii). 

\subsubsection{Proof of Corollary~\ref{cor:LFR-bandwidth}}\label{app:LFR-bandwidth}
Let $\mathcal D_n$ be the sigma-field generated by the full sample and the auxiliary randomization used for bandwidth selection. Write $\omega_0=\ell_\oplus(x)$ and fix $h=h_{n,j}$. Let $\hat\ell_h$ and $\hat\eta_h$ denote the full-sample regression and nuisance estimates at bandwidth $h$. Define $\hat w_{i,h}=w_h(x,X_i;\hat\eta_h)$, $a_{i,h}=\hat w_{i,h}d^2(\omega_0,Y_i)$, and $b_{i,h}=\hat w_{i,h}d^2(\hat\ell_h,Y_i)$, with full-sample averages $\bar a_h$ and $\bar b_h$. Put
\[s_h^2=\frac1n\sum_{i=1}^n(a_{i,h}-\bar a_h)^2,\qquad \hat s_h^2=\frac1n\sum_{i=1}^n(b_{i,h}-\bar b_h)^2.\]
The coefficient bounds in Appendix~\ref{app:LFR}, bounded response support, and the bounded kernel with compact support give $\max_{i\leq n}|a_{i,h}|=O_{\Prob}(h^{-1})$ and $n^{-1}\sum_{i=1}^n|\hat w_{i,h}|=O_{\Prob}(1)$. If $a_{i,h}^0$ denotes $a_{i,h}$ with the estimated weights replaced by their population counterparts, the coefficient estimation error is $O_{\Prob}((nh)^{-1/2})$ in the rescaled parameterization, while $n^{-1}\sum_{i=1}^nK_h(X_i-x)^2=O_{\Prob}(h^{-1})$. Consequently,
\[\frac hn\sum_{i=1}^n(a_{i,h}-a_{i,h}^0)^2=O_{\Prob}((nh)^{-1})=o_{\Prob}(1).\]
Combining this bound with the oracle variance limit and the verification of Assumption~\ref{ass:COIN-var} in Appendix~\ref{app:LFR} yields $hs_h^2\stackrel{\Prob}{\to}V(\omega_0)>0$ and $h\hat s_h^2\stackrel{\Prob}{\to}V(\omega_0)$. In particular, $\hat s_h^2/s_h^2\stackrel{\Prob}{\to}1$. Since $m/n\to0$ and $mh\to\infty$,
\[\frac{\max_{1\leq i\leq n}(a_{i,h}-\bar a_h)^2}{\min\{m,n-m\}s_h^2}=O_{\Prob}((mh)^{-1})=o_{\Prob}(1).\]
Conditional on $\mathcal D_n$, the working subsample is a simple random sample from the fixed values $a_{1,h},\ldots,a_{n,h}$. The finite-population central limit theorem in \citet[Theorem~1]{lidi:17}, applied along almost surely convergent subsequences of the preceding bounds, therefore gives a conditional normal approximation in probability. Its variance is
\[\Var\!\left(\left.\frac{\sqrt m\{m^{-1}\sum_{i\in I_m}a_{i,h}-\bar a_h\}}{\hat s_h}\,\right|\mathcal D_n\right)=\frac{n-m}{n-1}\frac{s_h^2}{\hat s_h^2}\stackrel{\Prob}{\to}1.\]
For the statistic and variance estimator at bandwidth $h$, $\hat V_{n,h}=h\hat s_h^2$, so the standardized COIN statistic at $\omega_0$ satisfies the exact decomposition
\begin{align*}
Z_{n,h}:=\frac{T_{m,n,h}(\omega_0)}{\hat V_{n,h}^{1/2}}&=\frac{\sqrt m\{m^{-1}\sum_{i\in I_m}a_{i,h}-\bar a_h\}}{\hat s_h}+R_{n,h},\\*
R_{n,h}&=\frac{\sqrt m(\bar a_h-\bar b_h)}{\hat s_h}.
\end{align*}
On the event $\hat\ell_h\in\mathcal B$ specified at the beginning of Appendix~\ref{app:app}, the squared-distance inequality gives
\[|R_{n,h}|\leq\frac{2D_{\mathcal B}\sqrt m}{\hat s_h}d(\hat\ell_h,\omega_0)\frac1n\sum_{i=1}^n|\hat w_{i,h}|=O_{\Prob}\!\left(\sqrt{mh}\,d(\hat\ell_h,\omega_0)\right)=o_{\Prob}(1),\]
where the last step follows from the estimator rate and the two corresponding restrictions in Proposition~\ref{prp:LFR:inf}(ii). Thus $Z_{n,h}$ has a conditional standard normal limit. As $J$ is fixed, these conclusions hold simultaneously over the grid:
\[\max_{1\leq j\leq J}\sup_{t\in\mathbb R}\left|\Prob(Z_{n,h_{n,j}}\leq t\mid\mathcal D_n)-\Phi(t)\right|\stackrel{\Prob}{\to}0,\]
where $\Phi$ is the standard normal distribution function. Since $\hat h$ is $\mathcal D_n$-measurable, the same bound applies to $Z_{n,\hat h}$. Evaluating at $t=z_{1-\alpha}$ and taking expectations proves the claimed coverage.

\section{Additional results for the phylogenetic analysis}\label{app:data-trees}

The branch length bounds in Figure~\ref{fig:data-trees} follow from the Euclidean representation of trees by their split lengths. Let $\bm\ell(T)=(\ell_1(T),\ldots,\ell_J(T))^\top$ record the lengths of all possible internal splits, assigning zero to absent splits. Let $I_m\subset\{1,\ldots,n\}$ denote the index set of the working subsample, with $|I_m|=m$. Write $\bar{\bm\ell}_m=m^{-1}\sum_{i\in I_m}\bm\ell(Y_i)$ and $c_m=m^{-1}\sum_{i\in I_m}\|\bm\ell(Y_i)\|^2$. Since BHV distance dominates Euclidean distance between split vectors,
\[Q_m(T)=\frac1m\sum_{i\in I_m}d_{\mathrm{BHV}}^2(T,Y_i)\geq c_m+\|\bm\ell(T)\|^2-2\bar{\bm\ell}_m^\top\bm\ell(T).\]
Let $\mathcal H$ be the collection of compatible sets of internal splits. The upper criterion threshold of the $95\%$ COIN region is
\[u=Q_n(\hat\omega)+z_{1-\alpha}\sqrt{\hat V_n/m},\qquad \alpha=0.05,\]
where $\hat\omega$ is the fitted Fr\'echet mean, $Q_n(\hat\omega)=n^{-1}\sum_{i=1}^n d_{\mathrm{BHV}}^2(\hat\omega,Y_i)$, and $\hat V_n$ is defined in Corollary~\ref{cor:COIN-var}. For split $j$, define
\[M_j^0=\max_{H\in\mathcal H:\,j\notin H}\sum_{k\in H}\bar\ell_{m,k}^2,\qquad M_j^+=\max_{H\in\mathcal H:\,H\cup\{j\}\in\mathcal H}\sum_{k\in H\setminus\{j\}}\bar\ell_{m,k}^2.\]
Every tree lacking split $j$ has criterion at least $c_m-M_j^0$. If this exceeds $u$, the split is present throughout the region. For a positive length $t$ of split $j$, a necessary condition for membership is
\[t^2-2\bar\ell_{m,j}t+c_m-M_j^+\leq u.\]
Solving this inequality and including zero whenever absence has not been excluded gives the displayed outer bounds. The maxima are computed over compatible hierarchies, so the bounds account for all tree topologies.

To assess sensitivity to the working subsample, we repeated the confidence construction using $50$ random subsamples of size $172$, holding the full sample and fitted mean fixed. The cartilaginous and ray-finned fish splits were present throughout every resulting $95\%$ region. The shark--skate split was required in $5$ of the $50$ regions, indicating greater sensitivity of this additional finding to the working subsample.

\begin{figure}[htbp]
\centering
\includegraphics[width=\textwidth]{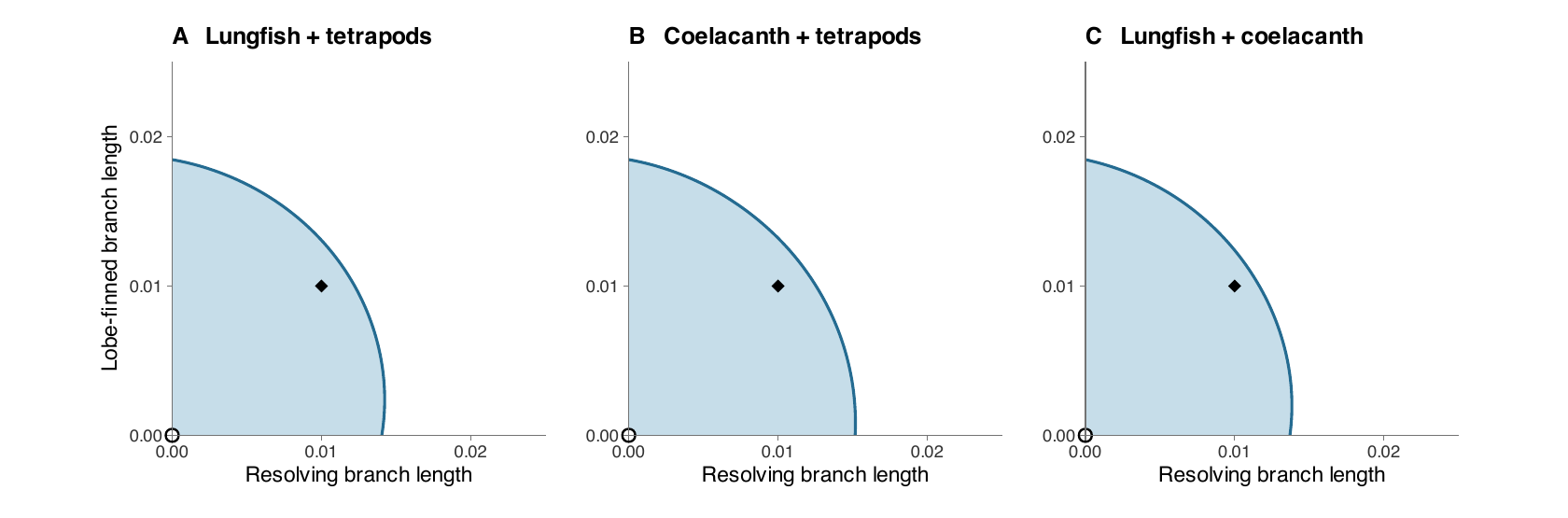}
\caption{Sections of the $95\%$ COIN region through three resolutions of the mean gene tree. The horizontal coordinate is the length of the branch defining the grouping named above each panel. The vertical coordinate is the length of the branch separating lobe-finned vertebrates (lungfish, coelacanth, and tetrapods) from the remaining taxa. The other five internal branches are fixed at their fitted lengths. Blue shading indicates acceptance; the open circle is the unresolved fitted mean, and the black diamond marks an accepted fully resolved tree with both additional branch lengths equal to $0.01$.}\label{fig:data-tree-resolutions}
\end{figure}

Figure~\ref{fig:data-tree-resolutions} displays sections of the region through three resolutions of the fitted mean. The five positive branches of the fitted mean are held fixed, while two additional branches vary: one separates lungfish, coelacanth, and tetrapods from the remaining taxa, and the other specifies the grouping named above the panel. Each section contains the tree with both additional lengths equal to $0.01$, establishing that all three fully resolved alternatives belong to the region.

\bibliography{collection}
\bibliographystyle{apalike}

\end{document}